\documentclass[fleqn,usenatbib]{mnras}

\usepackage{newtxtext,newtxmath}

\usepackage[T1]{fontenc}

\DeclareRobustCommand{\VAN}[3]{#2}
\let\VANthebibliography\thebibliography
\def\thebibliography{\DeclareRobustCommand{\VAN}[3]{##3}\VANthebibliography}

\usepackage{graphicx}	
\usepackage{amsmath}	
\usepackage{ulem}

\def\commenta{$^*$}

\usepackage{array}
\usepackage{xcolor}

\title[CM Mic; an ER UMa-type dwarf nova with standstills]{CM Microscopii: an ER UMa-type dwarf nova with a permanent-superhumper standstill}

\author[Y. Tampo et al.]{
Yusuke Tampo,$^{1,2}$\thanks{E-mail: yusuke@saao.ac.za (YT)}
David A. H. Buckley,$^{1,2,3}$
Nikita Rawat,$^{1,}$
Stephen B. Potter,$^{1,4}$
Patrick Woudt,$^{2}$
\newauthor
Paul J. Groot,$^{1,2,5}$ and 
Anke van Dyk$^{1,2}$ 
\\
$^{1}$South African Astronomical Observatory, PO Box 9, Observatory, 7935, Cape Town, South Africa\\
$^{2}$Department of Astronomy, University of Cape Town, Private Bag X3, Rondebosch 7701, South Africa\\
$^{3}$Department of Physics, University of the Free State, P.O. Box 339, Bloemfontein 9300, South Africa\\
$^{4}$Department of Physics, University of Johannesburg, PO Box 524, Auckland Park 2006, South Africa\\
$^{5}$Department of Astrophysics/IMAPP, Radboud University, PO Box 9010, 6500 GL Nijmegen, The Netherlands\\
}

\date{Accepted XXX. Received YYY; in original form ZZZ}

\pubyear{\the\year{}}

\begin{document}
\label{firstpage}
\pagerange{\pageref{firstpage}--\pageref{lastpage}}
\maketitle

\begin{abstract}

We report new optical studies of the cataclysmic variable, CM Mic, aiming to understand its hybrid light-curve properties of multiple dwarf-nova subtypes. The optical photometric observations covering superoutbursts and standstills that we study have been obtained from the Transiting Exoplanet Survey Satellite (TESS) and ground-based telescopes. We also use time-resolved spectra obtained with the Southern African Large Telescope and the 1.9-m telescope of the South African Astronomical Observatory.  We find that CM Mic in standstill shows a photometric period of 0.080340(3) d that coincides with the positive superhump period detected in superoutburst. Thus, CM Mic in standstill behaves as a permanent superhumper. By comparing its superhump properties in superoutbursts and standstills, we reveal that the permanent superhump period agrees with that in the middle of superoutbursts but does not evolve as in those, implying long timescales in accretion and mass-transfer rates.  Its alternation between the standstill and outburst states implies a change in the mass-transfer rate by a factor of $\geq$1.05--1.4 near the critical value. Its spectroscopic period is determined as 0.077059(3) d. Interpreting this as its orbital period, we obtain its mass ratio as 0.17(1), consistent with standard evolutionary models of cataclysmic variables.  The Doppler map of H$\alpha$ and a transient P Cygni profile in He~\textsc{i}~5876 imply that the narrow emission components in optical lines dominantly originate from disc winds. These points establish CM Mic as an important laboratory for studying the tidally unstable disc around the critical mass-transfer rate. 

\end{abstract}




\section{Introduction}
\label{sec:1}

Cataclysmic variables (CVs) are close binary systems that harbour an accreting white dwarf (WD) and a mass-transferring low-mass secondary star that fills its Roche lobe \citep[see][for a general review]{war95book, hel01book}. 
In the standard evolution models of CVs \citep[e.g.,][]{kni11CVdonor,sar23cvevol, tan26cvevolution}, magnetic braking is responsible for angular momentum loss from the system, and hence the mass-transfer rate, above the period gap in 2--3 hours; meanwhile, gravitational wave radiation is considered to play a role below the period gap.

If the magnetosphere of the WD is small enough, an accretion disc is formed around the WD. These non-magnetic CVs are largely divided into two subtypes: novalike (NL) variables and dwarf novae (DNe).  Optical light curves of DNe are characterized by quasi-periodic recurrent outbursts with an amplitude of 1--9 mag, a duration of a few days to months, and a cycle of weeks to decades. These DN outbursts are explained by the thermal-viscous instability model in an accretion disc \citep{osa96review, kim20thesis}. On the other hand, NLs show stable brightness because their disc remains in the high state due to the mass-transfer rate being above the critical accretion rate. 

In addition to DN outbursts, Z Cam-type DNe undergo standstills, a bright state lasting weeks to years immediately after an outburst \citep{rob73zcamhighspeed}. Most Z Cam-type DNe are found above the period gap. Since the thermal instability model explicitly assumes a constant mass-transfer rate, it fails to explain the alternation between outburst and standstill states in Z Cam-type DNe. Current models explain this phenomenon by a subtle change in the mass-transfer rate around the critical value \citep{mey83zcam, sma83DN, bua01zcam}. However, the amplitude of variation in the mass-transfer rate, its timescales, and their physical origin remain unclear. 

Most DNe below the period gap undergo less frequent superoutbursts with larger amplitude and longer duration, along with more frequent but less energetic normal outbursts (SU UMa-type DNe). Superoutbursts are accompanied by small modulations called (positive) superhumps, characterized by a superhump period $P_{\rm sh}$ slightly longer than the orbital period $P_{\rm orb}$ \citep[see][and their following series for the general properties of superhumps]{lem93tleo, Pdot}. A superhump period systematically changes through a superoutburst: stage A superhumps with the longest and stable period, stage B superhumps with an increasing period, and stage C superhumps with the shortest period. 
Positive superhumps are understood to be triggered by the 3:1 tidal resonance between the accretion disc and secondary star, which can be excited in a system with a mass ratio $q\leq0.3$ \citep[the tidal instability model; ][]{whi88tidal, hir90SHexcess}. 

A small but intriguing subset of non-magnetic CVs below the period gap shows evidence of their mass-transfer rates being near or even above the critical accretion rate. This is about an order of magnitude higher than those calculated below the period gap in standard CV evolution models. One of these populations is permanent superhumpers below the period gap \citep[e.g., ][and references therein]{pat99SH, ret00novaPS, bru23tesscvsII}.\footnote{There is a non-negligible number of permanent (positive) superhumpers \textit{above} the period gap \citep[e.g.,][]{pat99SH, bru23tesscvsII, bru24tesscvsIII, dag26tesscvs}. Although their high mass-transfer rates can be more easily understood in terms of binary evolution, the occurrence of the 3:1 tidal resonance in systems with large mass ratios poses another challenge in the tidal instability model \citep[see discussion in][]{mar26SH}.}  They stay in the high state of thermal instability and show positive superhumps. Because these systems are often associated with historical novae, \citet{liv87hibernation, liv92hibernation} proposed a post-nova hibernation scenario to explain their high mass-transfer rates.

The other population is ER UMa-type DNe. They are characterized by an extremely shortsupercycle $C_{\rm SO}$, below $\simeq$80 d \citep[][and references therein]{Pdot4}. \citet{osa95eruma, osa95rzlmi} have succeeded in reproducing their short superoutburst cycles due to their higher mass-transfer rates than those in standard SU UMa-type DNe. By analogy to permanent superhumpers, \citet{kat95eruma, nog95rzlmi} suggested that ER UMa-type DNe are a post-nova system; nevertheless, none of them are found to be associated with a historical classical nova. \citet{kat16rzlmi} discussed another possibility that a large mass ratio in RZ LMi may indicate an evolved donor and thus a higher mass-transfer rate.

Although permanent superhumpers and ER UMa-type DNe had been regarded as close but different populations, \citet{pat13bklyn} reported that since 2005, a previously-known permanent superhumper BK Lyn showed superoutbursts, with a 45-d supercycle in 2012. BK Lyn returned to the standstill state in late 2013 \citep{Pdot4}, but recently showed three superoutbursts in 2025 (see Appendix \ref{sec:bklyn}). Moreover, \citet{kat16rzlmi} found that RZ LMi occasionally shows a stable and bright state straight after the superoutburst for 26--48 d. Since these long superoutbursts are remarkably longer than its typical superoutbursts lasting $\simeq$6 d, they interpreted this phenomenon as the standstill state in RZ LMi. They also showed that such a transition requires a change in the mass-transfer rate by only a factor of $\simeq$2 near the critical value.  Later, \citet{kat21erumastandstill, kat23cmmic} reported more ER UMa-type DNe showing a similar standstill-like behaviour, including CM Mic.

CM Mic was initially identified as a DN candidate in the Edinburgh--Cape Blue Object Survey \citep[EC 20335$-$4332: ][]{che01ECCV} based on the weak Balmer and He~\textsc{ii} 4686\AA~ emission lines. They did not find any spectroscopic or photometric periods but suggested that it would be a short-orbital-period system based on the observed modulations. Later, based on the Transiting Exoplanet Survey Satellite (TESS) and All-Sky Automated Survey for SuperNovae (ASAS-SN) data, CM Mic was reclassified as an ER UMa-type DN with standstills (vsnet-chat 8992\footnote{\url{http://ooruri.kusastro.kyoto-u.ac.jp/mailarchive/vsnet-chat/8992}}).  \citet{kat23cmmic} presented a detailed analysis of the TESS observation of CM Mic in Sector 27 covering a superoutburst. They have established its mean superhump period as 0.080276(5) d. \citet{dag26tesscvs} also reported its superhump period of 0.08029 d using TESS Sectors 27 and 67, by jointly analysing the entire datasets. However, no orbital signal or other binary parameters have been constrained.
Its distance is 785.8$^{+25.8}_{-24.4}$ pc according to the Gaia EDR3 parallax measurements \citep{gaiaedr3, Bai21GaiaEDR3distance}. The total Galactic extinction towards the direction of CM Mic is $E(B-V)=$0.0316(8) mag \citep{sch11extinction}. 

In this paper, we obtained new optical observations of CM Mic to constrain its binary parameters and study the origin of its intriguing behaviours. This paper is structured as follows: Section \ref{sec:2} summarises an overview of our observations and reductions. Sections \ref{sec:3} and \ref{sec:4} present the analysis and results of photometric and spectroscopic observations, respectively. In Section \ref{sec:5}, we discuss the binary nature of CM Mic and its implications in accretion and binary physics. Section \ref{sec:6} summarises the paper. 


\section{Observations and reductions}
\label{sec:2}

We obtained the optical observations for CM Mic from multiple observatories and telescopes. The log for the ground-based observations is summarized in Table \ref{tab:log}. All observation epochs in this paper are converted and described in the Barycentric Julian Day (BJD).

\subsection{Photometric observations}
\label{sec:2.1}

\subsubsection{Ground-based time-resolved observations}

We obtained the time-series photometric observations on 5 nights in 2025 using the Mookodi \citep{era24mookodi} on the 1-m Lesedi telescope located at the Sutherland Observatory of the South African Astronomical Observatory (SAAO). Our $g$-band observations were performed with an exposure time of 15 s on all nights and calibrated with the nearby standard stars. The total exposure time is $\simeq$13.7 hr.

\subsubsection{Time-domain survey observations}

We extracted the long-term light curves from the ASAS-SN Sky Patrol \citep{ASASSN, koc17ASASSNLC, ASASSNV2}, the Asteroid Terrestrial-impact Last Alert System \citep[ATLAS; ][]{ATLAS, hei18atlas, smi20atlas, shi21atlas}, and Gaia DR3 \citep{gaaidr3lightcurve} to examine the global light curve over the years.

\subsubsection{TESS observations}

TESS \citep[][]{TESS} observed CM Mic (=TIC 91046109) in Sectors 27, 67, and 94. We downloaded the Simple Aperture Photometry (SAP) light curves through the \texttt{lightkurve} package \citep{lightkurve} from the MAST data archive at the Space Telescope Science Institute. We use the data with the \texttt{quality} flag $=0$.
The light curves with an exposure time of 120 sec are available for all three sectors. In addition, observations with a 20-sec exposure time are available in Sector 94. 

\subsection{Spectroscopic observations}
\label{sec:2.2}

\subsubsection{SALT/RSS}

CM Mic was observed by the Robert Stobie Spectrograph \citep[RSS;][]{kob03rss, bur03rss} mounted on the Southern African Large Telescope \citep[SALT; ][]{buc06salt, odo06salt} at the SAAO Sutherland Observatory, under the program of 2025-1-SCI-017 (PI: Y. Tampo). Because of the altitude-fixed design of SALT and the limited trackable time per visit (typically one hour), our time-resolved observations were divided into 13 visits. The individual visits consist of eight science frames, each with a 300-sec exposure time, and the following Argon arc image. We used the PG0900 grating ($R\sim900$) with a grating angle of 14.75$^\circ$, which covers 4065--7120\AA. Due to the gaps between the three cameras, spectra in the wavelength ranges of 5065--5125 and 6115--6170 \AA~ are unavailable.

\subsubsection{1.9m/SpUpNIC}

We also obtained the time-resolved spectra of CM Mic with the Spectrograph Upgrade: Newly Improved Cassegrain \citep[SpUpNIC;][]{spupnic} on the 1.9m telescope at the SAAO Sutherland Observatory on three nights in 2025, a total of 92 spectra. The exposure time of the individual spectrum was 600 sec, with the grating 6 ($R\sim1000$) covering 4500--7000\AA. 

\subsubsection{Data reduction}

All SALT/RSS and 1.9m/SpUpNIC images are processed in a standard manner of spectroscopic reductions with \texttt{IRAF} \citep{iraf} (bias subtraction, flat fielding, aperture determination, spectral extraction, wavelength calibration with arc lamp, and flux normalization by continuum). The wavelength in each spectrum is further corrected using the sky emission lines (5577.34 and 6300.30 \AA), which are visible in all frames in the background. Finally, we correct the barycentric velocity with the \texttt{astropy} package \texttt{coordinates.radial$\_$velocity$\_$correction} \citep{astropyv5}.
The flux-calibrated SpUpNIC spectrum on BJD 2460915.42 is obtained using the spectroscopic standard star LTT7379 observed under the same grating setups. 
Since we do not find any notable changes photometrically and spectroscopically over the 2025 SALT/RSS and 1.9m/SpUpNIC observation run (see Section \ref{sec:3} and \ref{sec:4}), we combine and analyse them as one dataset in the following sections. 


\section{Optical light curve analysis and results}
\label{sec:3}

\subsection{Overall optical light curve}
\label{sec:3.1}

\begin{figure*}
    \begin{center}
    \includegraphics[width=\linewidth]{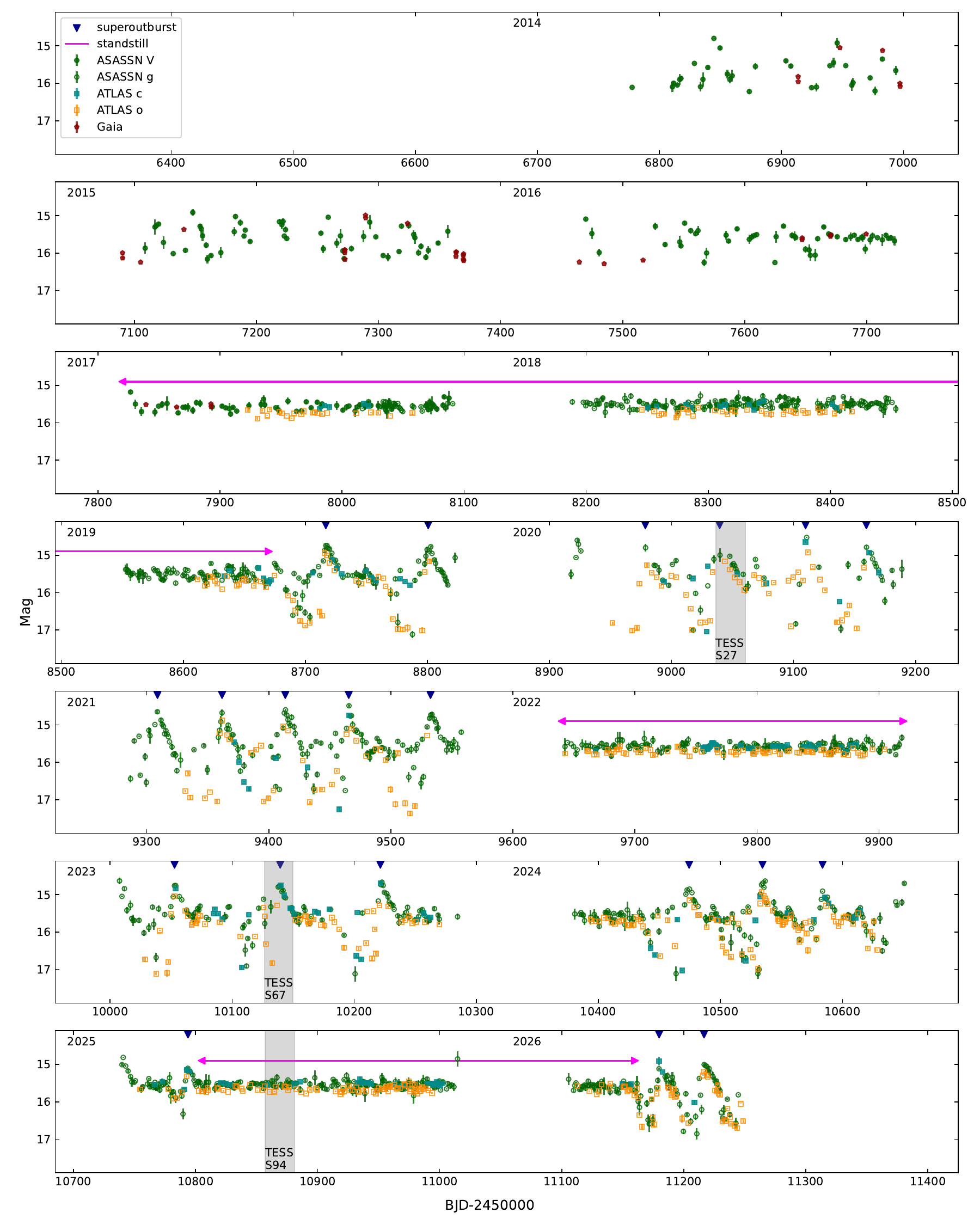}
    \end{center}
    \caption{
    Long-term optical light curve of CM Mic from  2014 to 2026. Open circles, filled circles, open squares, filled squares, and filled pentagons represent the data of ASASSN $g$, ASASSN $V$, ATLAS $o$, ATLAS $c$, and Gaia $G$ bands, respectively. 
    ASASSN and ATLAS data are binned in 1 d.
    The downward triangles indicate the epochs of the superoutbursts in CM Mic. The horizontal arrowed lines indicate the standstill states.
    The vertical shaded regions show the epochs of TESS Sectors 27, 67, and 94.
    \label{fig:longterm}
    }
\end{figure*}

\begin{figure}
    \begin{center}
    \includegraphics[width=\linewidth]{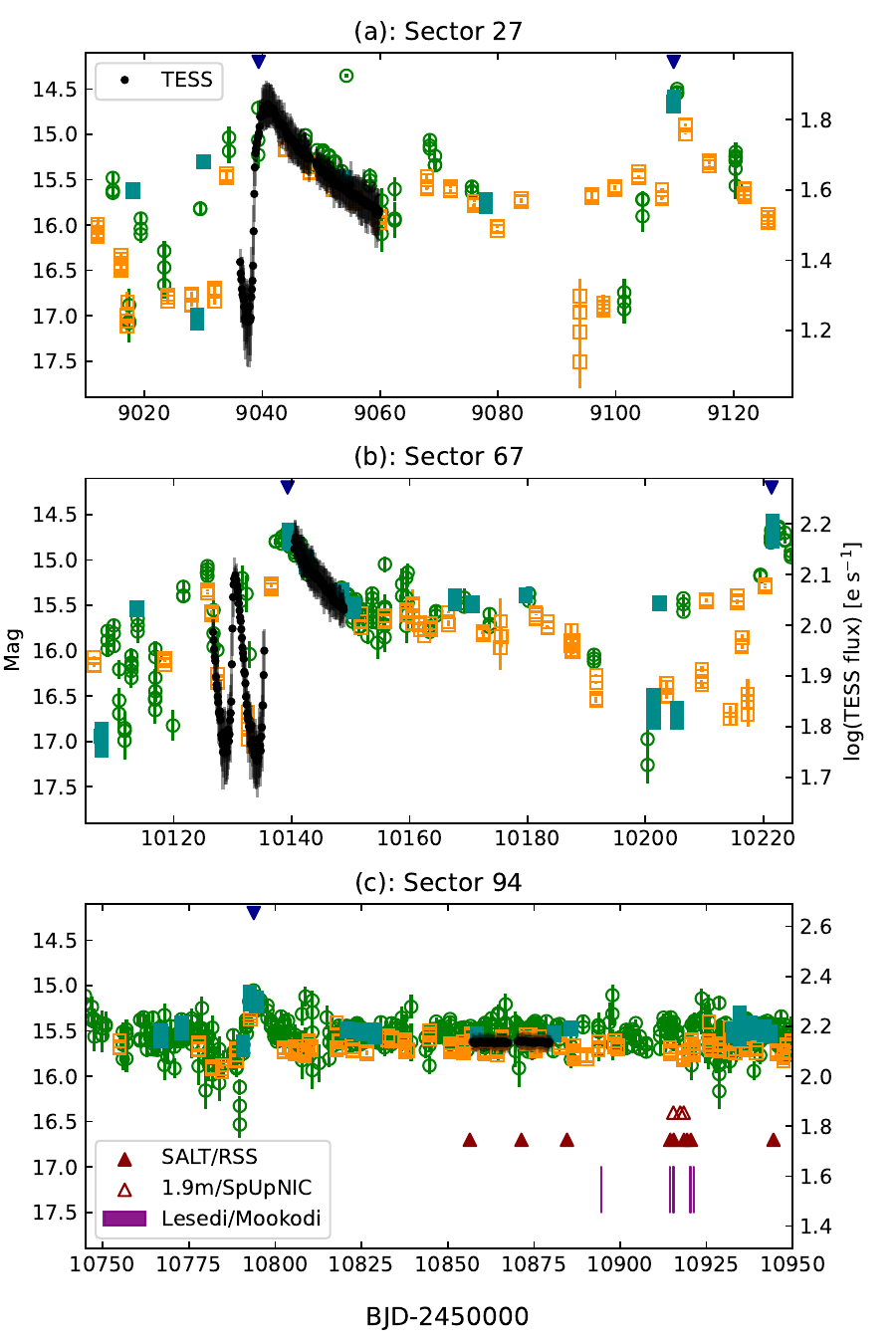}
    \end{center}
    \caption{
    The zoomed light curves around TESS Sectors 27, 67, and 94 in panels (a), (b), and (c), respectively. The markers are the same as in Fig. \ref{fig:longterm}.  Outbursts marked with the downward triangles are superoutbursts; all the other outbursts are normal ones. The TESS light curve is overplotted with black circles in units of TESS flux (e s$^{-1}$; right label). The light curve is binned in 0.1 d. The bars on the markers represent the maximum and minimum flux range (i.e., full amplitude) in the specific bins. The upward triangles and vertical lines in Panel (c) show the epochs of our spectroscopic observations with SALT/RSS (filled triangles), 1.9m/SpUpNIC (open triangles), and photometric observations with Lesedi/Mookodi.
    \label{fig:tesslc}
    }
\end{figure}

\begin{figure}
    \begin{center}
    \includegraphics[width=\linewidth]{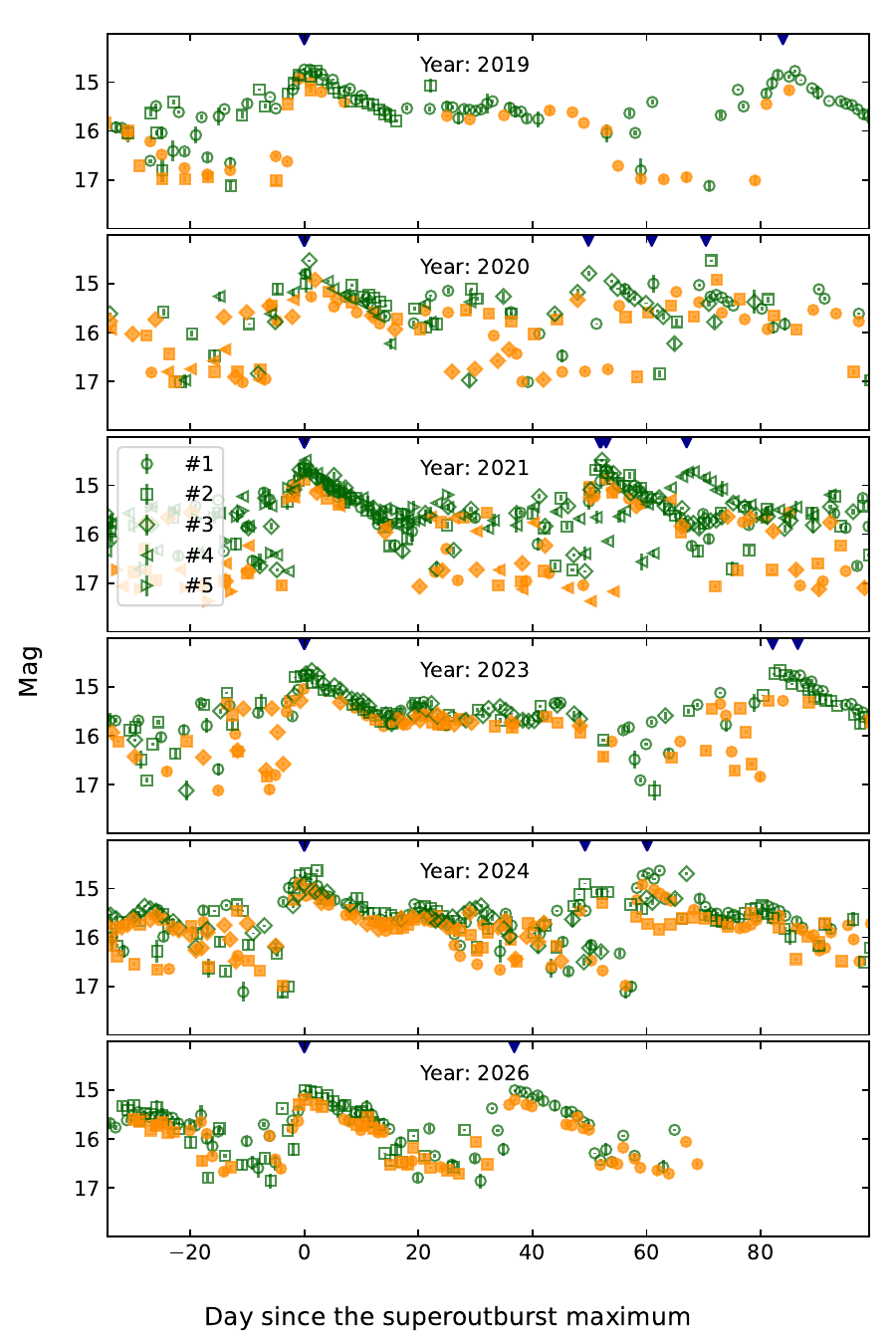}
    \end{center}
    \caption{
    Yearly profiles of superoutbursts and supercycles in 2019, 2020, 2021, 2023, 2024, and 2026 from top to bottom, horizontally shifted by the epochs of the superoutburst maxima. 
    The open and filled symbols represent data from ASASSN $g$ and ATLAS $o$ bands, respectively.
    The individual superoutburst cycles in each year are plotted with different symbol shapes.
    The downward triangles present the epochs of superoutburst maxima.
    \label{fig:SOprofile}
    }
\end{figure}

Fig. \ref{fig:longterm} represents the long-term optical light curve of CM Mic covering 13 years. As discussed in \citet{kat23cmmic}, the alternation between the DN and standstill states is clearly visible.  From the light curve morphology, we roughly assign BJD 2457820--2458670 (the 2017--2019 standstill), 2459640--2459920 (the 2022 standstill), and 2460805--2461160 (the 2025--2026 standstill) as the standstill states (marked with arrows in Fig. \ref{fig:longterm}). In other periods, CM Mic shows a series of quiescence and outbursts (DN state). Fig. \ref{fig:tesslc} presents the zoomed light curve around the three TESS Sectors. TESS Sectors 27 and 67 correspond to the DN state, while in Sector 94, CM Mic is in the 2025--2026 standstill.

The 2017--2019 and 2025--2026 standstills are terminated by dimming, typical of standstills in classical Z Cam-type DNe. The median ATLAS $o$-band magnitudes in the 2017--2019, 2022, and 2025--2026 standstills are 15.7(2), 15.73(9), and 15.68(8) mag, respectively, with no clear difference from each other. The ATLAS $c$-$o$ colour is stable between $-$0.1 and $-$0.2 mag over these three standstills. The duration of standstills varies from $\simeq$280--850 d, although exact durations are unknown due to the seasonal gaps. It is worth noting that there are no outbursts between the beginning of the 2024 season (BJD 2460381) and BJD 2460436 for 55 d, longer than any long superoutbursts (see later in this section). Hence, this period might be another standstill, although we cannot confirm due to the seasonal gap.

As clearly seen in panels (a) and (b) in Fig. \ref{fig:tesslc}, CM Mic shows two types of outbursts: normal outbursts (e.g. an outburst that peaks on BJD 2460130 in panel (b)) and superoutbursts (e.g. an outburst that peaks on BJD 2460139 in panel (b)). Superoutbursts in CM Mic with decent coverage reach brighter than 15.0 mag and last $\geq$17 d, with highly variable duration and supercycle from superoutburst to another. Its normal outbursts peak around 15.5 mag and last for only $\simeq$2 d, with an outburst cycle of 4--6 d, examined by eye with the limited cadence of light curves. Such two types of outbursts are commonly observed in ER UMa-type DNe \citep[][and references therein]{kat13erumareview}. We identify the superoutbursts in CM Mic based on the arbitrary criteria of an outburst brighter than 15.0 mag and longer than 14 d (marked with downward triangles in Figs. \ref{fig:longterm}, \ref{fig:tesslc}, and \ref{fig:SOprofile}). The first outbursts in 2020, 2023, and 2025 are presumably superoutbursts, although their outburst profiles are not well constrained due to the seasonal gaps. It must be noted that outbursts observed between 2014 and 2016 do not meet these criteria; they show peaks around or fainter than 15.0 mag, durations of 10--15 d, and cycles of $\simeq$35 d, located between normal outbursts and superoutbursts in later years. A lack of time-resolved observations prevents us from determining whether these outbursts are superoutbursts or not.

The yearly change in the superoutburst durations and cycles in CM Mic is presented in Fig. \ref{fig:SOprofile}. The supercycle of each year is estimated as 84, 50--70, 52--67, 82--86, 50--60, and 37 d in 2019, 2020, 2021, 2023, 2024, and 2026, respectively, although in 2019 and 2026 only two superoutbursts are used to determine these values. It is apparent in Fig. \ref{fig:SOprofile} that the longer supercycle is associated with a superoutburst followed by the plateau phase around 15.7 mag before the rapid decline. A small brightening event is seen at the end of this plateau phase in some cases (e.g., the first superoutburst in 2019 and the second and third superoutbursts in 2024), which \citet{kat23cmmic} discussed as reminiscent of the brightening events at the transition from stage B to C superhump phases seen in SU UMa-type DNe. Hereafter, we will refer to these superoutbursts with a late plateau phase as a long superoutburst, to distinguish them from standstills lasting months to years. This does not necessarily mean physical differences between long superoutbursts and standstills. Indeed, the brightness of this plateau phase is broadly the same as that in the standstills. 

As discussed in \citet{kat23cmmic}, in late 2020 and 2021, its superoutburst behaviour is closer to that of classical ER UMa-type DNe; the superoutbursts last $\simeq$18 d, with short supercycles of $\simeq$50 d, and more frequent normal outbursts are observed between the superoutbursts. However, the third superoutburst in 2020, which is covered in Sector 27 (panel (a) in Fig. \ref{fig:tesslc}), and the fourth superoutburst in 2021 are long superoutbursts.  
In 2026, the superoutburst maxima are slightly fainter than in previous years, and the supercycle is even shorter (37 d), potentially the same state as in 2014--2015, although a longer baseline is required to confirm this. In the other years, CM Mic shows long superoutbursts. The durations of the plateau phase are $\simeq7$ d in 2024 and $\simeq30$ d in 2019 and 2023. The superoutburst in 2025 (BJD 2460793) is separated by $\geq$53 d from the peak of the first outburst in 2025 (BJD 2460740). Instead of the normal outbursts observed between all other superoutbursts, CM Mic dims by $\simeq$0.3 mag for $\simeq$10 d, and then enters the next superoutburst (Panel (c) in Fig. \ref{fig:tesslc}). After this superoutburst, CM Mic smoothly enters the 2025--2026 standstill.

\subsection{Superhumps and their periods}
\label{sec:3.2}

\begin{figure}
    \begin{center}
    \includegraphics[width=\linewidth]{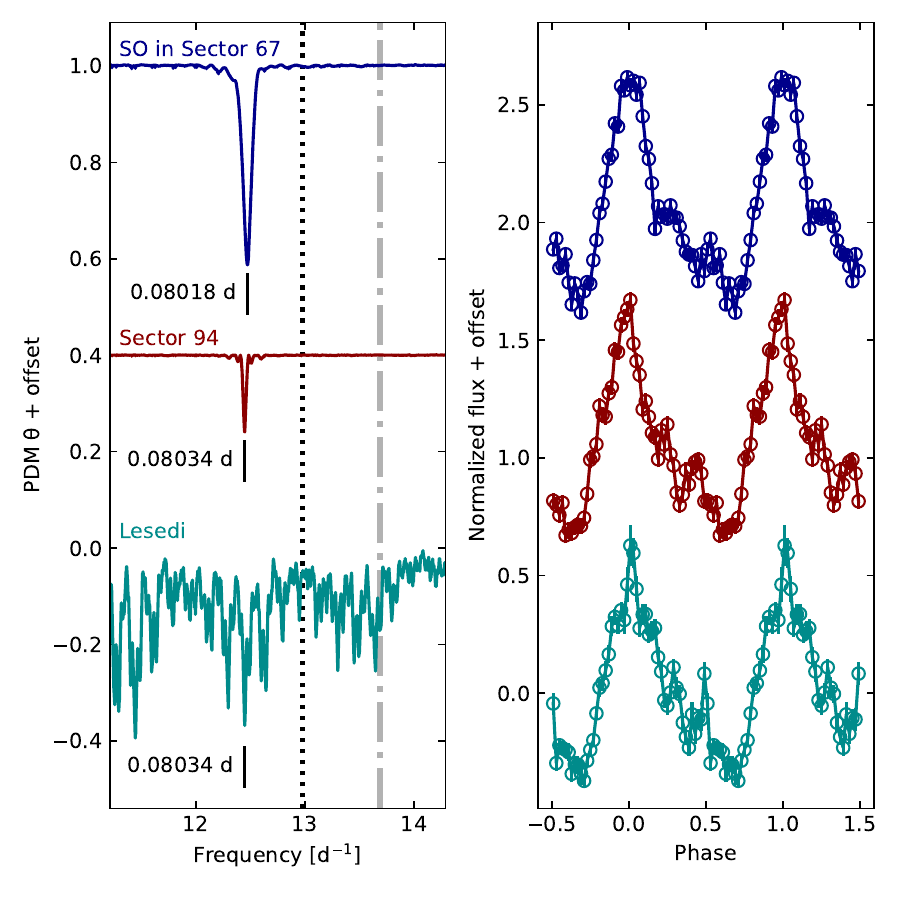}
    \end{center}
    \caption{
        \label{fig:pdm}
    PDM analysis (left) and the folded light curve (right) at their best period in units of normalized flux, for the superoutburst (BJD 2460140.5--2460149.9) in TESS Sector 67, the 2025--2026 standstill in Sector 94, and that observed by Lesedi, from top to bottom. The best period is shown below the power spectra. In the left panel, the dotted and dot-dashed vertical lines represent the spectroscopic and negative superhump periods listed in Table \ref{tab:1}, respectively. 
    }
\end{figure}

\begin{figure}
    \begin{center}
    \includegraphics[width=\linewidth]{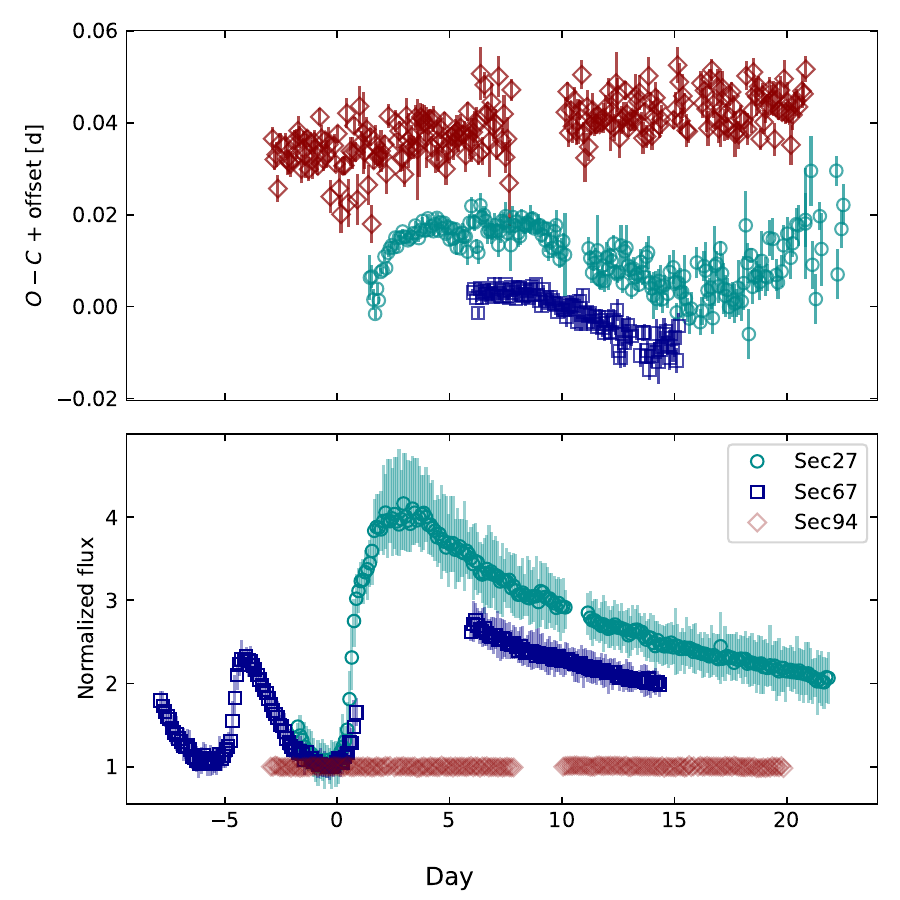}
    \end{center}
    \caption{
        \label{fig:OCdiagram}
    The $O-C$ diagram of superhump maxima (top) and normalized light curves (bottom) of three TESS Sectors (circles, squares, and diamonds for Sectors 27, 67, and 94, respectively). The light curves are binned in the same manner as Fig. \ref{fig:tesslc}. We use 0.08030 d for $C$ in the $O-C$ diagram. The x-axis is shifted so that the timing of the superoutburst rise matches between Sectors 27 and 67. 
    The $Observed$ epochs of superhump maxima in Sector 27 were taken from \citet{kat23cmmic}.
    }
\end{figure}

\begin{figure}
    \begin{center}
    \includegraphics[width=\linewidth]{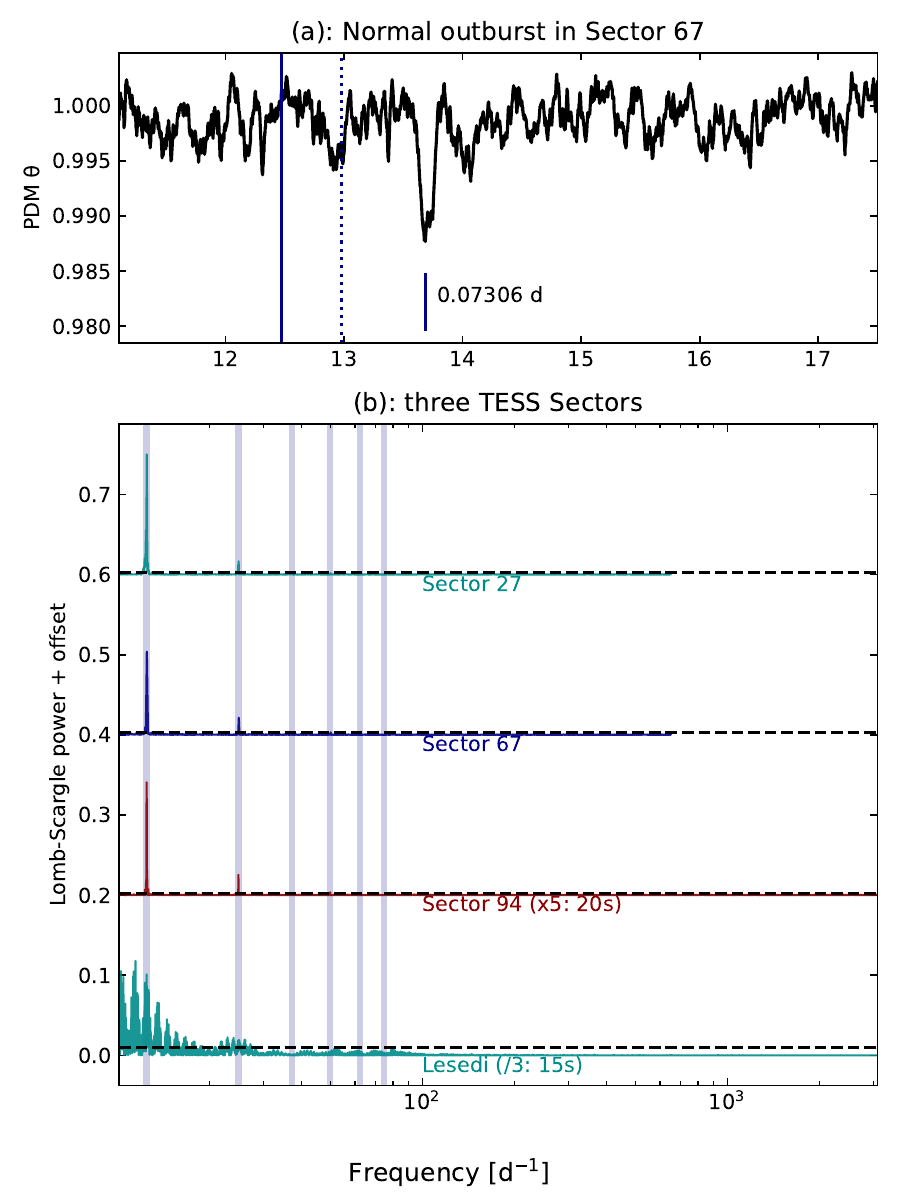}
    \end{center}
    \caption{
    The PDM power spectrum during the normal outburst (BJD 2460126.5--2460135.5) in TESS Sector 67 (panel a) and the Lomb-Scargle power spectra in the three TESS Sectors and Lesedi from top to bottom (panel b).
    We use 20-s exposure data for Sector 94. The results of Sector 94 and Lesedi are scaled (multiplied by 5 and divided by three, respectively) for better visualization.
    The solid and dotted vertical lines represent the positive superhump in the standstill (and its harmonics) and spectroscopic periods in Table \ref{tab:1}. 
    The horizontal dashed line in panel (b) corresponds to the 3-$\sigma$ level of the false-alarm rate in each Sector.
    \label{fig:LS_TESS}
    }
\end{figure}

We applied the phase dispersion minimisation \citep[PDM; ][]{PDM} for the determination of superhump periods and their errors following \citet{Pdot2}. 
Before the period analyses, we removed the global trend of outburst rise, decline, and possible background variation by obtaining a smoothed light curve via locally weighted polynomial regression \citep[LOWESS; ][]{LOWESS}.  The determined periods are listed in Table \ref{tab:1}. We also employed the Lomb-Scargle analysis \citep{LombScargle} in the \texttt{astropy.timeseries} package \citep{astropyv5} in a search for other periodicities. The superhump maxima were determined by fitting the template superhump profile created in each Sector following \citet{kat13j1939v585lyrv516lyr}. We used the 120-s exposure data for the periodogram and $O-C$ analysis of superhumps. We note that we also analysed the TESS light curve of Sector 27 in the same manner and obtained consistent results with \citet{kat23cmmic}.

\begin{table}
	\centering
    \caption{Summary of detected periods in CM Mic}\label{tab:1}
	\begin{tabular}{rl} 
  \hline              
     & Period [d]\\ 
    \hline
    Sector 27 -- stage A superhumps & 0.0817(2)\commenta \\
    Sector 27 -- stage B superhumps &  0.080251(6)\commenta \\
    Sector 67 -- stage B superhumps & 0.080177(5) \\
    Sector 67 -- negative superhumps & 0.07306(6)\\
    Sector 94 -- permanent superhumps & 0.080340(3) \\
    Lesedi -- permanent superhumps & 0.080335(3) \\
    \hline
    RSS$+$SpUpNIC -- H$\alpha$ emission& 0.077059(3) \\
    SpUpNIC -- H$\alpha$ emission& 0.0770(1) \\
    RSS -- H$\alpha$ emission& 0.077059(3) \\
    RSS -- H$\beta$ emission & 0.07706(4) \\
    RSS -- H$\gamma$ emission & 0.07706(4)\\
    \hline
    \multicolumn{2}{l}{\commenta Taken from \citet{kat23cmmic}.}
	\end{tabular}
\end{table}

Figure \ref{fig:pdm} represents the results of the PDM analysis. During the superoutburst observed in Sector 67 (BJD 2060140--2060150), we detect a positive superhump period of 0.080177(5) d, as expected. This period is slightly shorter than those of stages A and B superhumps listed in \citet{kat23cmmic}.  Figure \ref{fig:OCdiagram} presents the $O-C$ diagram of superhump maxima and the corresponding light curve in three TESS Sectors. By examining the $O-C$ diagram and light curve, the superoutburst in Sector 67 covers the beginning part of the stage B superhumps. This naturally explains its shorter period than the global stage B superhump period determined in Sector 27, since the positive superhump period monotonically increases over the stage B superhumps.

During the 2025--2026 standstill covered by TESS Sector 94 and Lesedi, we detect periods (0.080340(3) and 0.080335(3) d in TESS and Lesedi, respectively) consistent with that of positive superhumps in superoutbursts. The folded profile shows a clear single-peaked profile, further supporting that these modulations are positive superhumps excited by the 3:1 tidal resonance. Thus,  CM Mic in standstill behaves as a permanent positive superhumper. By fitting the $O-C$ diagram of Sector 94, we obtain the upper limit of the superhump period derivative $P_{\rm dot}$ ($=\dot{P}_{\rm SH} / P_{\rm SH}$) as $-$2.3(1.1) $\times 10^{-6}$. Thus, the positive superhump period does not significantly change over four weeks in Sector 94. The superhump period in Lesedi/Mookodi, which we observed 2--6 weeks after Sector 94, remains consistent with that in Sector 94. These agree with the fact that the positive superhump period in permanent superhumpers fluctuates at much lower rates \citep[e.g., $|P_{\rm dot}| \simeq 10^{-6}$ in V1974 Cyg; ][]{ret97v1974cygSH, ski97v1974cyg}, compared to $P_{\rm dot} \geq 1 \times 10^{-5}$ in CM Mic and other ER UMa-type DNe in superoutbursts \citep{kat23cmmic, Pdot}. The mean superhump amplitude from the Lesedi observations is $\simeq$0.07 mag. This amplitude agrees with that of BK Lyn in the standstill state \citep{pat13bklyn} and is much smaller than those during superoutbursts of standard SU UMa-type DNe. It must be noted that, interestingly enough, a possibility of CM Mic being a permanent superhumper has already been pointed out in the original classification paper by \citet{che01ECCV} based on the small amplitude of the overall light curve and its likely short orbital period.

Since one of the aims of this paper is to find the binary parameters of CM Mic, we search for other periodicities possibly associated with the orbital motion or WD spin. Because the positive superhump period is known to be a few per cent longer in SU UMa-type DNe, and 4.6\% in the case of BK Lyn in standstill \citep{pat13bklyn}, the expected orbital period is around 0.074--0.080 d or a frequency of 12.5--13.5 d$^{-1}$. On the other hand, the WD spin can be as short as tens of seconds in CVs (van Dyk et. al., in prep.) to close to the orbital period.  The result of the PDM analysis for the TESS Sector 67 data during the normal outburst (BJD 2460126--2460136) is presented in panel (a) of Fig. \ref{fig:LS_TESS}.  The strongest signal is found at 0.07306(6) d. If this is the orbital period, the superhump period excess is $\simeq$12\% for stage A superhumps, unacceptably large compared to other CVs below the period gap \citep{kat13qfromstageA}. Moreover, the significance of this period in the time-resolved spectra falls below the 3$\sigma$ level (see Section \ref{sec:4.2}). Thus, we instead interpret this period as negative superhumps, which are often observed in quiescence and normal outbursts of ER UMa-type DNe \citep[][and references therein]{ohs14eruma}. The most accepted explanation of negative superhumps is a tilted or warped disc and its retrograde nodal precession (e.g., \citealt{pat93v603aql, sma09negativeSH, woo09negativeSH}, but also see discussion in \citealt{val26superhumps}). It must be noted that we cannot rule out the possibility that this periodicity is a contaminated signal from a nearby star due to the large pixel size in TESS. Future ground-based observations are still required to confirm the existence and behaviour of negative superhumps in CM Mic, although their period annoyingly coincides with the 1-d alias of positive superhumps.  We further performed the Lomb-Scargle analysis for these datasets and the 20-sec exposure data in TESS Sector 94. These results are presented in panel (b) of Figure \ref{fig:LS_TESS}. We find significant periodicities only at the harmonics or one-day aliases of positive superhumps. Hence, we do not find any possible periodicity of the WD spin or quasi-periodic oscillations, although the shortest possible periods for the WD spin (below $\simeq$1 min) cannot be fully excluded due to the TESS and Lesedi/Mookodi cadence.


\section{Spectral analysis and results}
\label{sec:4}

\subsection{Overall optical spectrum}
\label{sec:4.1}

\begin{figure}
    \begin{center}
    \includegraphics[width=\linewidth]{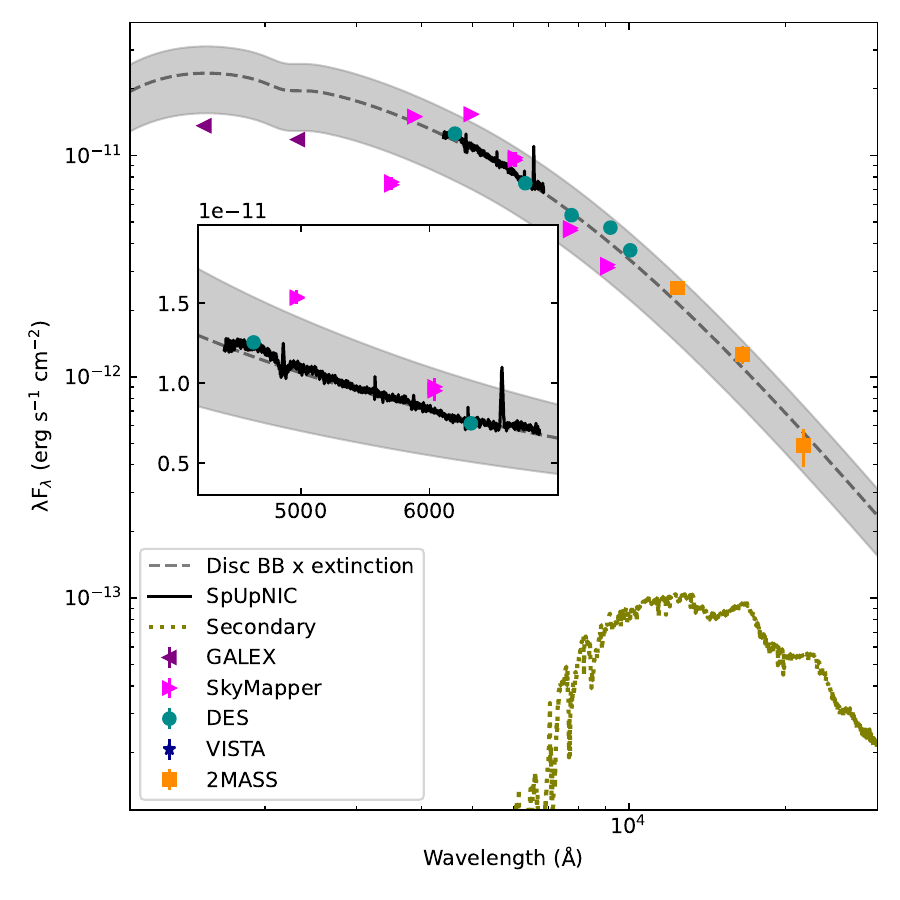}
    \end{center}
    \caption{
    \label{fig:SED}
    The UV--optical--IR SED of CM Mic from archival surveys (see the figure legend). 
    The solid line shows the flux-calibrated spectrum of CM Mic observed with SpupNIC on BJD 2460915.42.
    The dashed line represents the disc blackbody (disc BB) model assuming $\dot{M}_{\rm acc} = 1.2 \times 10^{-9}$ M$_\odot$ yr$^{-1}$, ${M}_{\rm WD}=0.8~{\rm M}_\odot$, $i=56^\circ$, and $d=785.9$ pc (see text for other parameters), taking into account the extinction \citep{fit99extinction}. The shared region corresponds to the error range of the inclination at this WD mass. The dotted line shows an M5.2V stellar spectrum as the secondary star based on the binary parameters of CM Mic and the evolutionary model (see Section \ref{sec:5.1}).}
\end{figure}

\begin{figure*}
    \begin{center}
    \includegraphics[width=\linewidth]{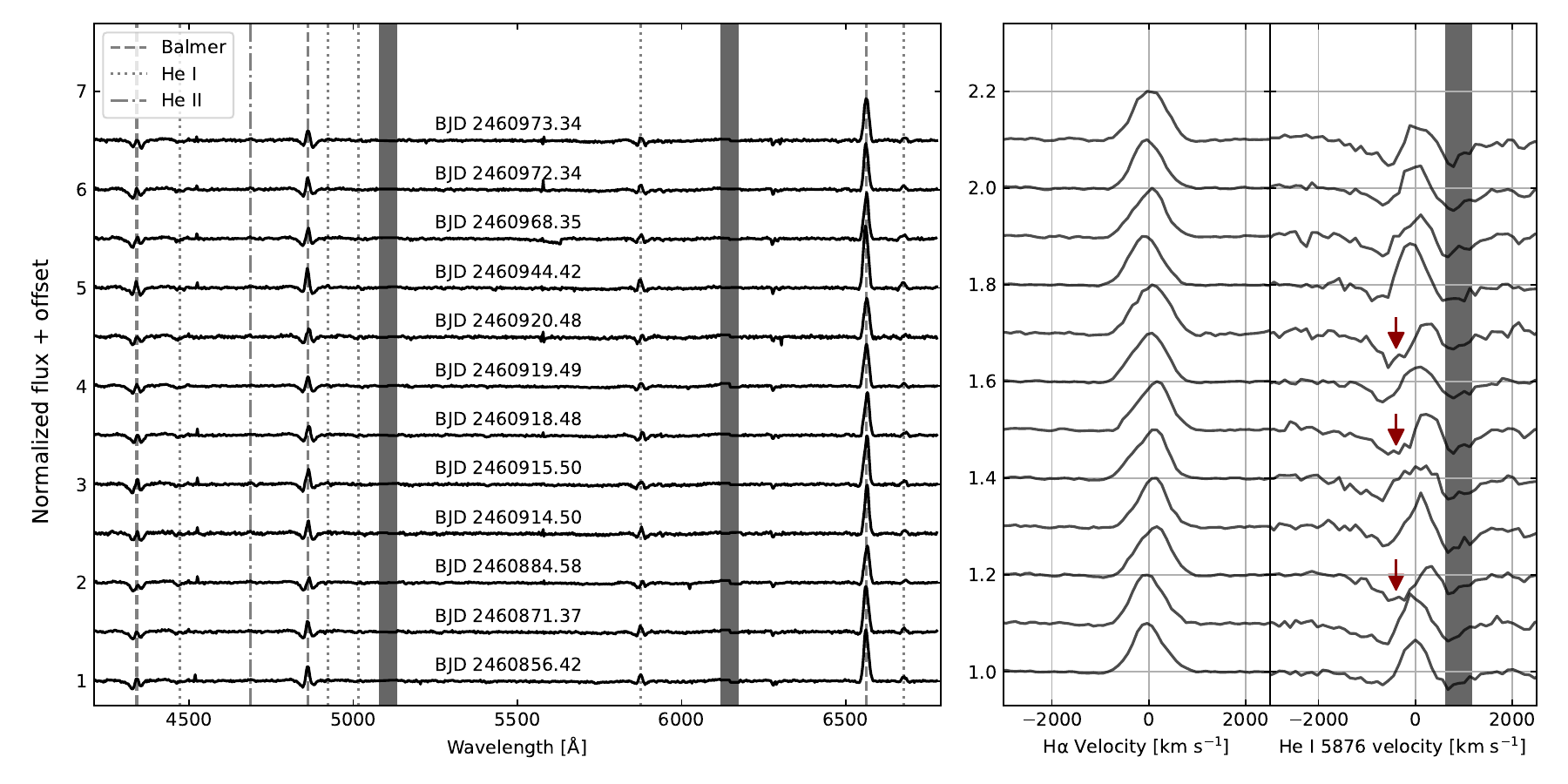}
    \end{center}
    \caption{
    The nightly normalized spectra of CM Mic observed by SALT. The observed epochs are shown above the spectra. The vertical lines indicate the wavelengths of the Balmer (dashed), He~\textsc{i}~(dotted), and He~\textsc{ii}~(dot--dashed) series. The shaded wavelength ranges are unavailable due to the camera gaps.
    The right panels show the zoomed spectra around H$\alpha$ and He~\textsc{i}~5876 in units of velocity. H$\alpha$ is scaled for visualization purposes. The transient blue-shifted absorption component in He~\textsc{i}~5876 is marked with an arrow. The shaded region in the panel of He~\textsc{i}~5876 indicates the wavelength of Na~D absorption.
    \label{fig:saltspec}
    }
\end{figure*}

Figure \ref{fig:SED} shows the overall ultraviolet (UV) -- optical -- infrared (IR) spectrum energy distribution (SED) of CM Mic, from GALEX \citep{revised_GALEX}, SkyMapper \citep{skymapperdr4}, Dark Energy Survey \citep{desdr2}, VISTA Hemisphere Survey \citep{vistaVHS}, and 2MASS \citep{2MASSpoints}, along with the flux-calibrated spectrum in the standstill observed by SpUpNIC on BJD 2460915.42. It must be noted that the state (i.e., in standstill, DN (super)outburst, or quiescence) of CM Mic should vary from survey to survey, or even within one survey dataset. Nevertheless, the overall SED is reasonably approximated by the blue continuum from an optically thick disc blackbody model with high-state accretion rates, expected in high-state CVs (dashed line assuming an accretion rate of $1.2 \times 10^{-9}$ M$_\odot$ yr$^{-1}$; see discussion in Section \ref{sec:5.1}). Given the long duty cycle of outbursts in the DN state and the presence of the standstills, it is reasonable that the majority of observations are obtained in the high state. The GALEX and SkyMapper $u$-band observations being fainter than the simple disc blackbody model could be due to the Balmer jump, or simply because these observations are obtained in lower states.

The nightly averaged and normalized SALT spectra of CM Mic, all taken during the 2025--2026 standstill, are presented in Fig. \ref{fig:saltspec}. 
Table \ref{tab:lines} summarizes the equivalent width (EW) and the full width at half maximum (FWHM) of Balmer lines. The Balmer lines show a strong but narrow (FWHM $\sim$ 16~\AA~ in H$\alpha$) emission component. In H$\beta$ and H$\gamma$, this narrow emission component is superimposed by a broader absorption component (FWHM  $\sim$ 33~\AA~in H$\beta$). He~\textsc{i} 4471, 4922, 5016, 5876, 6678, and 7065\AA~ show a similar complex line profile with broader absorption and narrower emission components (see also Fig. \ref{fig:saltlines}). A weak emission from He~\textsc{ii} 4686\AA~ is identified as well. 
The broad absorption component in high-state CVs is often associated with the optically thick accretion disc \citep[e.g.,][]{mor02DNspec}; meanwhile, there are multiple possible origins of the emission component (see Section \ref{sec:5.3}).
The overall spectral features are consistent with those in \citet{che01ECCV} and similar to BK Lyn in standstill \citep{rin96bklyn} and ER UMa and DI UMa in outburst \citep{mor02DNspectralatlas}.
In the entire dataset of our spectroscopic observations, we did not find any appearance, disappearance, or significant profile changes in Balmer and helium lines, except He~\textsc{i}~5876. 
The zoomed panels in Fig. \ref{fig:saltspec} show that the emission line profile of H$\alpha$ is almost symmetric, with subtle changes between nights expected from orbital motion. The line profile of He~\textsc{i}~5876, however, sometimes greatly differs from that of H$\alpha$. 
In addition to the broad absorption seen in other lines, a transient blue-shifted absorption component is present on BJD 2460884, 2460918, and 2460920, which we interpret as a P Cygni profile. On these dates, this P Cygni profile was stable during the SALT observation runs for 40 min. The P-Cygni absorption has the minimum at the velocity of $\simeq$400 km s$^{-1}$ and extends to $\simeq1000$ km s$^{-1}$.  Generally, in optical spectra of high-state CVs, a P Cygni profile is the most commonly seen in He~\textsc{i}~5876, which is believed to originate from disc winds \citep[][and references therein]{kaf04windfromCV, cun23nloutflow}.  

\subsection{Time-resolved spectra}
\label{sec:4.2}

\begin{figure*}
    \begin{center}
    \includegraphics[width=\linewidth]{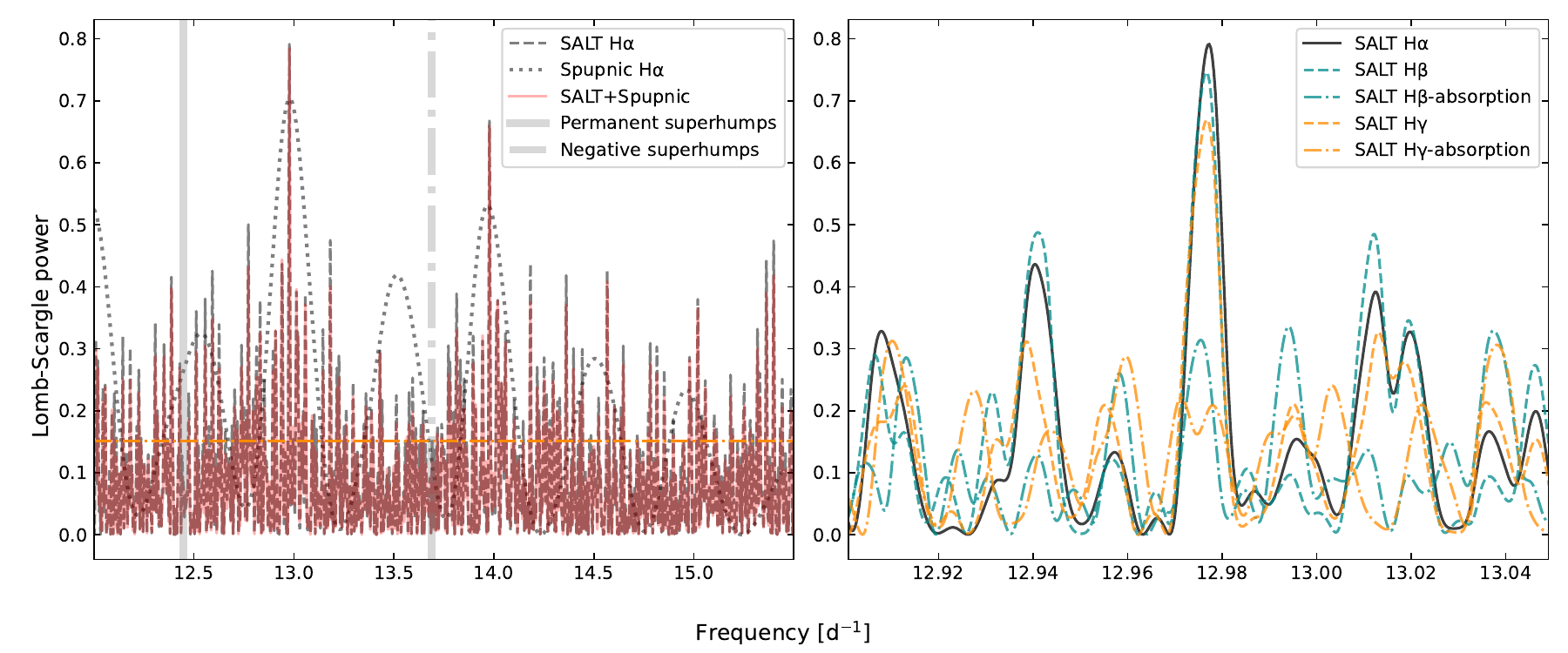}
    \end{center}
    \caption{
        \label{fig:LS_spec}
    Left: Lomb-Scargle power spectra of the H$\alpha$ radial velocities from SALT/RSS (dashed), 1.9m/SpUpNIC (dotted), and combined (solid) datasets. 
    The solid and dot-dashed vertical lines indicate the positive and negative superhump periods from Sector 67. The dashed horizontal line indicates the 3$\sigma$ level of a false alarm rate.
    Right: Lomb-Scargle power spectra of Balmer lines in RSS. The solid, cyan dashed, cyan dot-dashed, orange dashed, and orange dot-dashed lines represent H$\alpha$, H$\beta$ emission, H$\beta$ absorption, H$\gamma$ emission, and H$\gamma$ absorption components, respectively.
    }
\end{figure*}

\begin{figure*}
    \begin{center}
    \includegraphics[width=\linewidth]{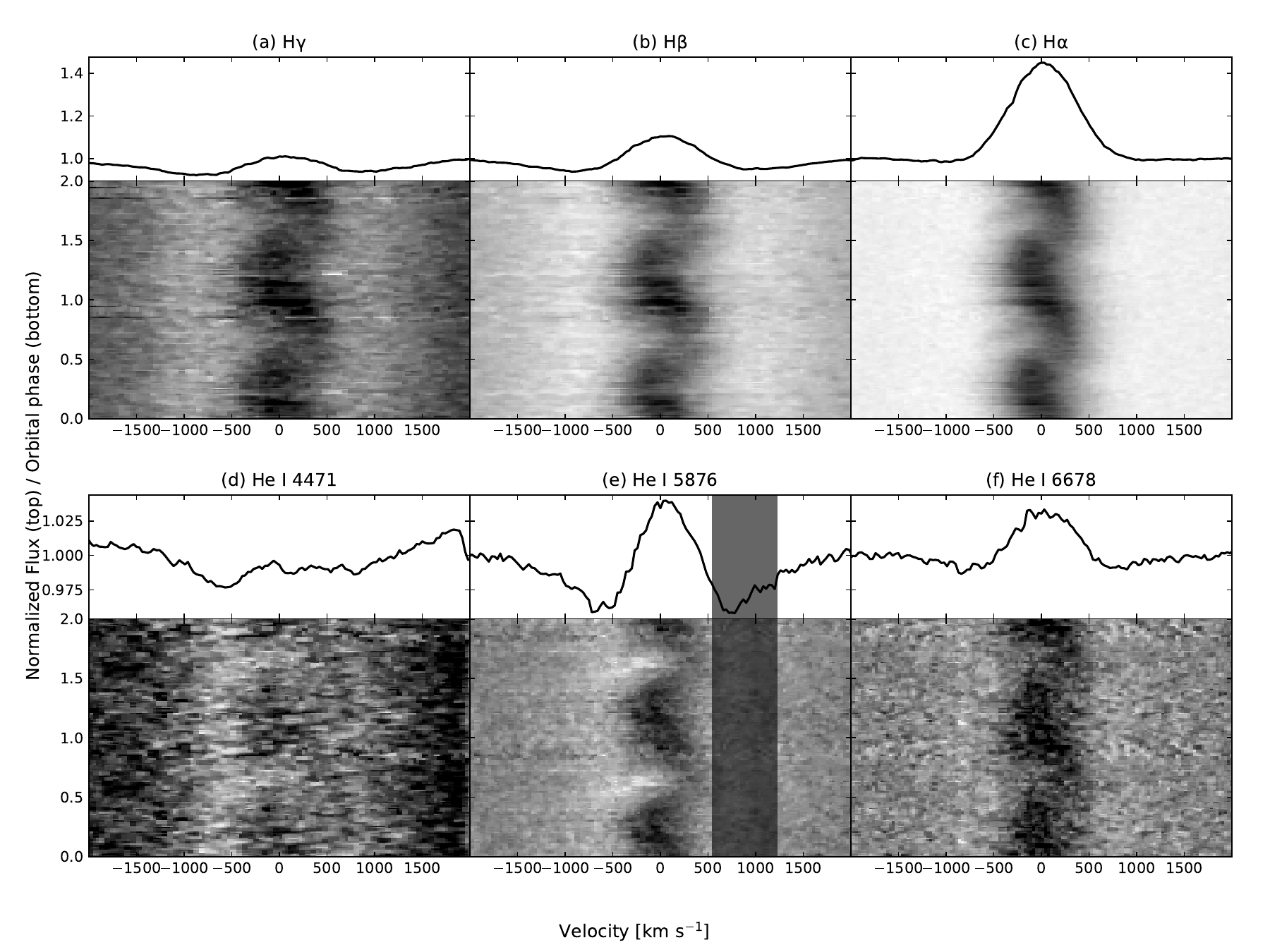}
    \end{center}
    \caption{
        \label{fig:saltlines}
    The SALT/RSS averaged (top) and phase-folded (bottom) line profiles of the Balmer (Panels a, b, and c) and He~\textsc{i} series (Panels d, e, and f), folded using the orbital ephemeris in Equation \ref{eq:ephem}. 
    }
\end{figure*}

\begin{figure}
    \begin{center}
    \includegraphics[width=\linewidth]{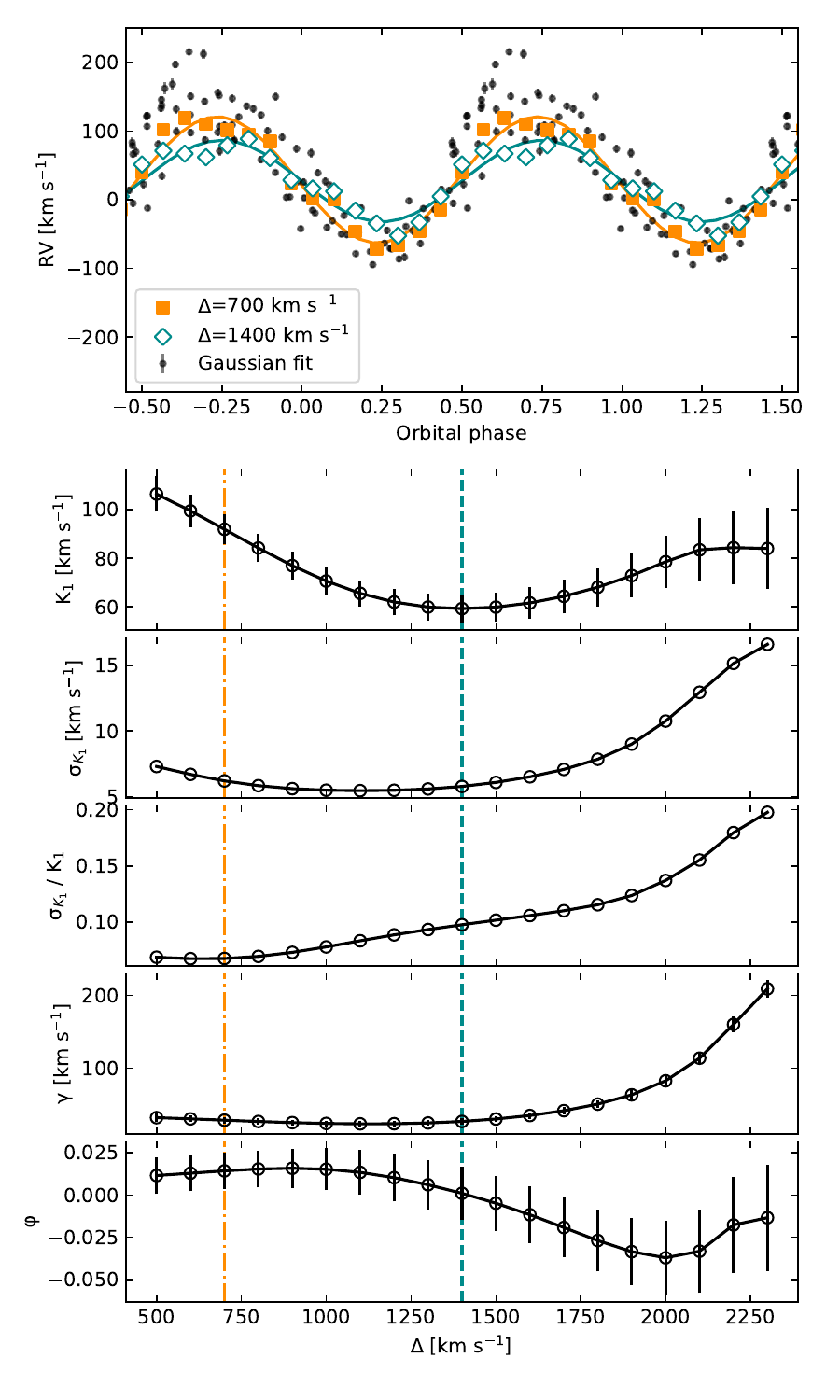}
    \end{center}
    \caption{
    \label{fig:diagnostics}
    Top: the H$\alpha$ radial velocities with the double-Gaussian method (filled and open squares for $\Delta=700$ km s$^{-1}$ and $1400$ km s$^{-1}$, respectively) and with the Gaussian fitting to the line profile (filled circles), folded with the ephemeris Eq. \ref{eq:ephem}. The solid lines represent the best-fit sinusoidal curves.
    Bottom: the diagnostic diagram of the double-Gaussian technique. This diagram includes the fitting results of the semi-amplitude of the radial velocity $K_1$, error of the semi-amplitude $\sigma_{K_{1}}$, fractional amplitude error $\sigma_{K_{1}} / K_1$, gamma velocity $\gamma$, and orbital phase offset $\phi$ from BJD 2460915.281, from top to bottom. The 700 and 1400 km s$^{-1}$ separations are marked with dot-dashed and dashed vertical lines, respectively.
    }
\end{figure}

One of our aims of time-resolved spectra is to find the spectroscopic period of CM Mic, which should be interpreted as its unknown orbital period. We first applied the double-Gaussian technique \citep{sha83kraur} to the H$\alpha$ emission line in the individual spectra (104 and 92 spectra from SALT/RSS and 1.9m/SpUpNIC, respectively). However, this does not yield any statistically significant periodicity, given the low signal-to-noise ratios (SNR) in the continuum. Instead, we fit the Balmer line profiles of the individual spectra with a Gaussian function to determine their central wavelength. We utilize one Gaussian function for H$\alpha$ and two Gaussian functions for H$\beta$ and H$\gamma$ to fit both the emission and absorption components simultaneously. In the latter cases, we treat all the parameters of the two Gaussian functions as an independent set to fit a possible misalignment in their orbital phasing. The obtained central wavelengths are converted to the radial velocity from the air wavelengths of the Balmer lines. Then we perform the Lomb-Scargle analysis for velocities to find the best spectroscopic periods of each line and each component. Its 1$\sigma$ error in the Lomb-Scargle analysis is determined via the bootstrap method by performing 100 analyses randomly containing 50\% of the dataset. The resulting periods are summarized in Table \ref{tab:1} together with the superhump periods.

The left panel of Fig. \ref{fig:LS_spec} presents the result of the Lomb-Scargle analysis for the radial velocities of H$\alpha$ with three datasets: RSS (dashed), SpUpNIC (dotted), and those combined (solid).  The best spectroscopic period from the combined dataset is determined as 0.077059(3) d, within the error ranges of the RSS and SpUpNIC datasets. This period is strongly preferred among other 1-d aliases, because a rough estimate of the orbital period of CM Mic is 0.074-0.080 d, as discussed in Section \ref{sec:3.2}. This yields its superhump period excess during the standstill as 4.2(1)\%. We note that even after omitting the spectra with the P Cygni profile in He~\textsc{i}~5876, we find a spectroscopic period consistent with the above value. The results of the Lomb-Scargle analysis of H$\beta$ and H$\gamma$ with the SALT/RSS dataset are presented in the right panel of Fig. \ref{fig:LS_spec}. We find that the periodicities of the emission component of these lines are consistent with that of H$\alpha$, as expected. The bootstrap method, however, fails to determine the periods of the absorption components in H$\beta$ and H$\gamma$ due to larger errors in radial velocities. A similar periodicity of absorption components is indicated in the power spectrum, though. 

Figure \ref{fig:saltlines} represents the averaged and phase-folded SALT/RSS spectra with this spectroscopic period. The higher SNR in the phase-folded spectra, especially at the line wings, now allows us to perform the double-Gaussian method \citep{sha83kraur} and to determine the further binary parameters in CM Mic. This method employs two Gaussian window functions to measure the velocity at the red and blue line wings, which most likely reflects the radial velocity of the innermost disc and hence the WD itself. We first fold the SALT/RSS spectra into 15 phase bins. The sigma of the two Gaussian window functions is fixed to 150 km s$^{-1}$ based on the resolving power of RSS. We employ the separations $\Delta$ of two Gaussian functions from 500 to 2300 km s$^{-1}$, with a step of 100 km s$^{-1}$. For each separation, the derived radial velocity curve is fitted with a sinusoidal function with the radial velocity semi-amplitude $K_1$, the gamma velocity $\gamma$, and the phase zero epoch $T_0$. The resulting diagnostic diagram is presented in the lower panels of Fig. \ref{fig:diagnostics}.  In this method, the separation at the minimum of the fractional error of the semi-amplitude $\sigma_{K_{1}} / K_1$ is normally chosen to interpret the resulting radial velocity amplitude as that of the WD. In our case, we find the corresponding separation at $\Delta=700$ km s$^{-1}$. However, this separation is roughly equal to the FWHM of H$\alpha$ (16\AA $\simeq$ 730 km s$^{-1}$) and apparently does not trace the emission line wing. We instead take $\Delta=$1400 km s$^{-1}$, corresponding to the largest separation just before $\sigma_{K_1}$ shows a significant increase, following the original procedure in \citet{sha83kraur}. Given the full-width at zero intensity (FWZI) of H$\alpha$ being roughly 1500 km s$^{-1}$ in the averaged profile, the obtained values with the separation $\Delta=$1400 km s$^{-1}$ must reflect more realistic radial velocities of the inner disc. For both separations, the resulting radial velocities and the best-fit sinusoidal curve are presented in the top-right panel of Fig. \ref{fig:diagnostics}. The fitted results are presented in Table \ref{tab:2}. The obtained ephemeris with the separation $\Delta=1400$ km s$^{-1}$ is presented in Equation \ref{eq:ephem} as the spectroscopic, and hence orbital, ephemeris of CM Mic.

\begin{equation}
    T_{\rm 0} = {\rm BJD~} 2460915.281(1) +  0.077059(3) \times E
    \label{eq:ephem}
\end{equation}

\noindent
In the top panel of Fig. \ref{fig:diagnostics}, we also plot the radial velocities obtained by the Gaussian fitting to the H$\alpha$ emission profile of individual SALT/RSS spectra for comparison. The best-fit parameters for this case, listed in Table \ref{tab:2}, indicate that the Gaussian fitting method essentially traces the radial velocities of the narrower emission component, which is measured with the separation $\Delta=700$ km s$^{-1}$.

In the phase-folded Balmer and He~\textsc{i} lines (Fig. \ref{fig:saltlines}), the S-curve modulation from the narrow emission component dominates the spectral changes across the entire orbital phase. These plots clearly show that the radial velocity curves of this narrower emission component in all presented lines follow a similar orbital phasing as those of the H$\alpha$ wings and hence WD, rather than opposite. The symmetric profile of the averaged spectrum in He~\textsc{i}~5876 supports that the P Cygni profile is a transient event rather than a persistent feature.

\begin{table}
	\centering
    \caption{The fitting results of the radial velocities of H$\alpha$ determined by the double-Gaussian method and Gaussian fit to the line profile.}\label{tab:2}
	\begin{tabular}{rrrr} 
  \hline              
    & Semi-amplitude& $\phi$\commenta & $\gamma$ \\ 
    & km s$^{-1}$ &  & km s$^{-1}$ \\ 
    \hline
    $\Delta=$700 km s$^{-1}$& 92(6) & 0.01(1) &  29(4) \\
    $\Delta=$1400 km s$^{-1}$& 59(6) & 0.00(1) &  27(4) \\
    Gaussian fit & 99.8(7) & 0.02(1) & 38.3(5)\\
    \hline
    \multicolumn{4}{l}{\commenta Phase difference of the sine function fit from the obtained ephemeris.}
	\end{tabular}
\end{table}


\section{Discussion}
\label{sec:5}

\subsection{Binary parameters of CM Mic}
\label{sec:5.1}

\begin{figure}
    \begin{center}
    \includegraphics[width=\linewidth]{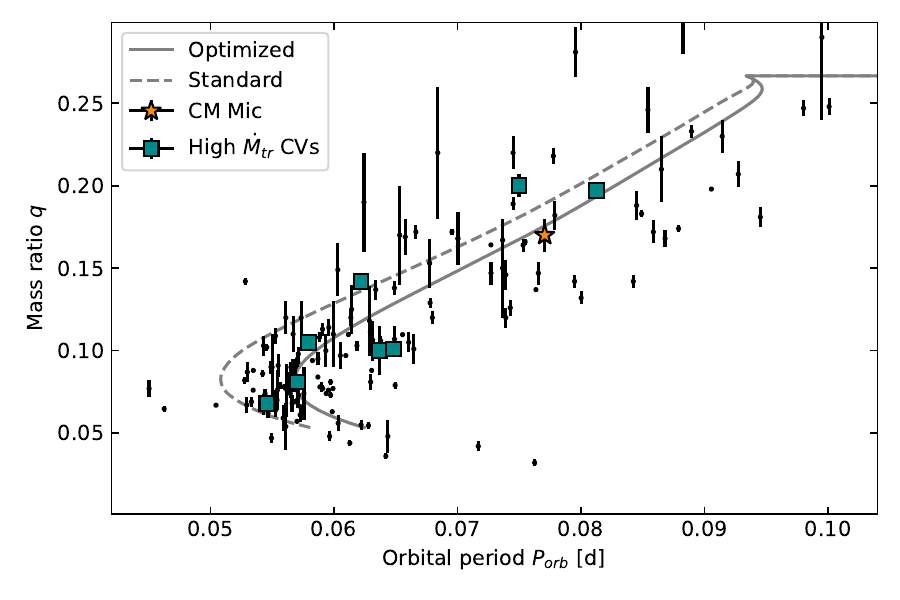}
    \includegraphics[width=\linewidth]{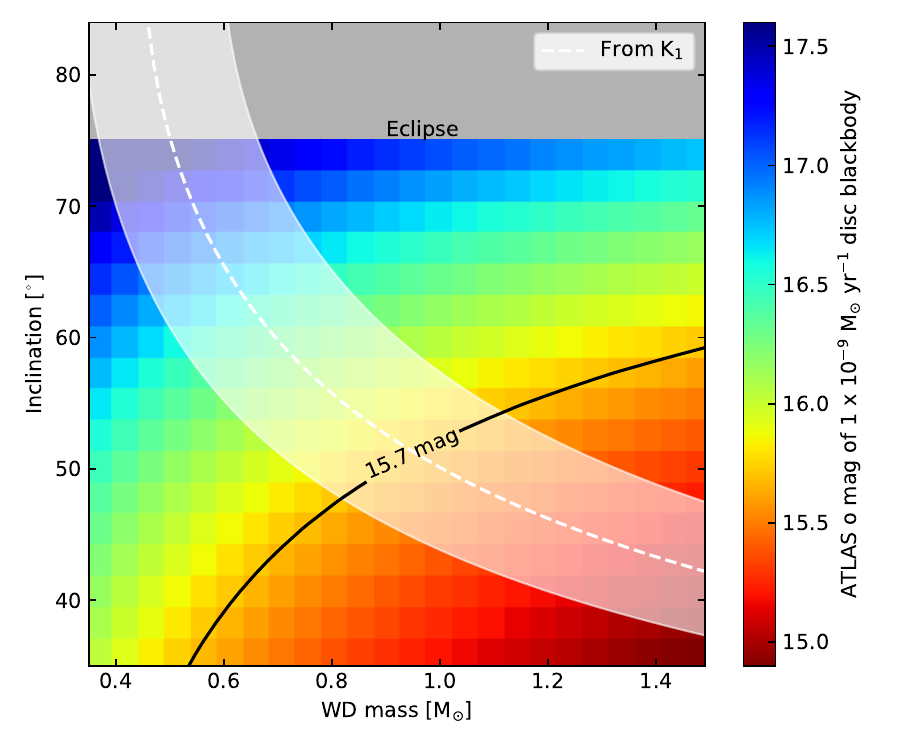}
    \end{center}
    \caption{The constrained binary parameters of CM Mic.
    Top: the orbital periods vs. mass ratios of CVs below the period gap. The small dots present the non-magnetic CVs \citep[][and references therein]{kat22updatedSHAmethod, kat23j0940, liu23tesssuuma, kol24gaia23er, tam24j0302, tam25wzsgetess, liu24susuma, pav25j2126, sos25j0001j0038v452cas, tov25v498hya}. The star and square markers represent CM Mic and high-mass-transfer-rate CVs below the period gap in Table \ref{tab:3}. The dashed and dotted lines show the standard and optimal evolutionary path of non-magnetic CVs from \citet{kni11CVdonor}.
    Bottom: the expected ATLAS $o$-band magnitude of the standard disc model with an accretion rate of $1 \times 10^{-9}$ M$_\odot$ yr$^{-1}$ at the distance of CM Mic in the WD mass -- inclination plane. The black solid line indicates the median brightness in the standstill (ATLAS $o~\simeq$15.7 mag) of CM Mic. The white dashed line represents the relation between these two parameters based on the observed $K_1$ (Eq. \ref{eq:k1vel}). The shaded region represents the 1$\sigma$ uncertainty. The inclination above 75$^\circ$ is unfavourable due to the absence of eclipses in CM Mic.
    \label{fig:binary}
    }
\end{figure}

We here constrain the binary parameters of CM Mic (Table \ref{tab:3}). The spectroscopic period serves as the most reliable orbital period in non-eclipsing CVs, especially in such a low-mass-ratio CV with permanent superhumps. We thus use our spectroscopic period (0.077059(3) d) based on the combined dataset from SALT/RSS and 1.9m/SpUpNIC as the orbital period in the following discussions. 
Based on the thermal-tidal instability model, \citet{kat13qfromstageA} derived the relation between a superhump period excess in the stage A superhumps and a mass ratio, assuming that the stage A superhump period reflects the dynamical precession rate at the 3:1 resonance radius. By using this orbital period and the stage A superhump period \citep[0.0817(2) d: ][]{kat23cmmic}, the mass ratio of CM Mic is obtained as 0.17(1).

The top panel of Fig. \ref{fig:binary} shows the diagram between the orbital period and mass ratio of non-magnetic CVs below the period gap, together with the evolutionary models in \citet{kni11CVdonor}. CM Mic is located exactly along the calculated evolutionary path. Thus, in this respect, it is impossible to distinguish the evolutionary status of CM Mic from that of other standard non-magnetic CVs.
Under this interpretation, the stellar parameters of the secondary star at the closest orbital period are taken from \citet{kni11CVdonor} ($P_{\rm orb} = 0.0765$ d, $q=0.173$,  $R_2=0.173$ R$_\odot$, and the stellar type of M5.2V). By assuming solar metallicity and interpolating the stellar models in \texttt{BT-Settl} \citep{all12btsettl}, the calculated stellar spectrum is plotted in Fig. \ref{fig:SED}. This is two orders of magnitude fainter than the observed continuum in standstill even at $\simeq$7000 \AA, explaining the lack of stellar features of the secondary star in the optical spectrum and the SED.

\begin{table*}
	\centering
    \caption{Binary parameters of CM Mic and selected high mass-transfer rate CVs below the period gap}\label{tab:3}
	\begin{tabular}{ccccccc} 
  \hline              
    Name &  $P_{\rm orb}$ & $P_{\rm sh}$ & $q$ & $C_{\rm SO}$ & long superoutburst & reference \\ 
     & [d] & [d] &  & [d] & or standstill & \\
    \hline
    CM Mic & 0.077059(3) & 0.0817(2)\commenta & 0.17(1) & 50--80 & $\checkmark$ & this work, 1 \\ 
    DI UMa & 0.054564(2) &  0.05532(1) & 0.068 & 31 &  & 2, 3, 4 \\
    MASTER OT J172758.09$+$380021.5 & 0.05704(4) & 0.05829 & 0.081 & 50--100 &  & 4, 5 \\
    RZ LMi & 0.05792 & 0.0602(1)\commenta & 0.105(5) & 19--60 & $\checkmark$ & 6\\ 
    V1159 Ori & 0.062178(1) & 0.06430(5) &  0.142(6) & 45--53 &  & 7, 8 \\
    ER UMa & 0.06366(3) & 0.06604(9)\commenta & 0.10(2) & 44--58 & & 7, 9 \\ 
    IX Dra & 0.0648(2) & 0.06725(4)\commenta & 0.101(9) & 54 &  & 10, 11\\
    BK Lyn & 0.07498(5) & 0.078567(5) & 0.200(7) & 45 & $\checkmark$ & 8, 12, 13, 14\\
    V1974 Cyg & 0.0812585(5) & 0.0850(2) & 0.197(5) & --- & NL & 8, 15, 16\\
    CP Pup & $\sim0.065$  & --- & --- & --- & NL & 17, 18 \\
    \hline
    \multicolumn{7}{l}{\commenta: stage A superhump}\\
    \multicolumn{7}{l}{Reference; 
    1: \citet{kat23cmmic}, 
    2: \citet{tho02gwlibv844herdiuma}, 
    3: \citet{rut09diuma}, 
    4: \citet{pav21MOTJ1727}, 
    5: \citet{tho16CVs}, 
    }\\ \multicolumn{7}{l}{
    6: \citet{kat16rzlmi}, 
    7: \citet{tho97erumav1159ori}, 
    8: \citet{pat05SH}, 
    9: \citet{ohs14eruma}, 
    10: \citet{tho20cvrvs}, 
    }\\ \multicolumn{7}{l}{
    11: \citet{liu23tesssuuma}, 
    12: \citet{rin96bklyn}, 
    13: \citet{pat13bklyn}, 
    14: \citet{Pdot4}, 
    15: \citet{ret97v1974cygSH}, 
    16: \citet{bru23tesscvsII}, 
    }\\ \multicolumn{7}{l}{
    17: \citet{bru22tesscvsI}, 
    18: \citet{ver24cppup}
    }\\
	\end{tabular}
\end{table*}


The simple Keplerian motion of a binary system, together with this mass ratio $q$, the orbital period $P_{\rm orb}$, and assuming that the observed $K_1$ corresponds to the radial velocity semi-amplitude of the WD, allows us to constrain the inclination $i$ of the system as a function of the WD mass $M_{\rm WD}$. This relation with the radial velocity amplitude obtained with the separation $\Delta=1400$ km s$^{-1}$ is presented in Eq. \ref{eq:k1vel}, where $G$ is the gravitational constant, and $K_2(=K_1 / q)$ is the radial velocity of the secondary star.

\begin{equation}
    M_{\rm WD} \sin^3 i = \frac{P_{\rm orb} K_2 \left(K1 + K2 \right)^2}{2 \pi G} = 0.45^{+0.14}_{-0.12} ~{\rm M}_\odot
    \label{eq:k1vel}
\end{equation}

\noindent
This relation is presented in the bottom panel of Fig. \ref{fig:binary}. The absence of eclipses in CM Mic suggests that its inclination must be smaller than at least 75$^{\circ}$, following \citet{EclipseMapping}. The typical WD mass of 0.8 M$_\odot$ in CVs below the period gap \citep{pal22WDinCVs} yields an inclination $i=56(8)^{\circ}$. 
We note that the radial velocity amplitude obtained with the separation $\Delta=700$ km s$^{-1}$ yields $M_{\rm WD} \sin^3 i = 1.68^{+0.37}_{-0.31}$ M$_\odot$. Even $i=75^{\circ}$ gives the WD mass $M_{\rm WD} \geq1.52$ M$_\odot$, unrealistically large for a WD binary, and this radial velocity amplitude must not represent that of the WD.


We further constrain the possible ranges of the WD mass and the inclination. Under the thermal instability model, the lower limit of the mass-transfer rate in CM Mic during the standstill can be constrained because, in standstill, the mass transfer rate must exceed the critical accretion rate. This critical accretion rate $\dot{M}_{\rm crit}$ as a function of the orbital period is given by Equation 13 in \citet{dub18diskinstability}. The orbital period of CM Mic yields its $\dot{M}_{\rm crit} \simeq 1.0 \times 10^{-9}$ M$\odot$ yr$^{-1}$.  Following \citet{dub18diskinstability} and incorporating the simple limb-darkening effect \citep{pac80ugem} and the interstellar absorption, we calculated the ATLAS $o$-band magnitude of the standard disc model with an accretion rate of $1.0 \times 10^{-9}$ M$\odot$ yr$^{-1}$ at the \textit{Gaia} distance of CM Mic, assuming that the inner disc extends to the WD surface \citep{fon01whitedwarf} and the outer disc radius is equal to the 3:1 tidal resonance radius \citep{whi88tidal}. 
The calculated ATLAS $o$-band magnitudes on the WD mass -- inclination diagram are plotted in the bottom panel of Fig. \ref{fig:binary}. Given the observed $o\sim15.7$ mag in the standstill of CM Mic, the parameter space with the calculated magnitudes brighter than 15.7 mag is disfavoured. This is because the required accretion rate, and hence the mass-transfer rate in the standstill, to explain the observation in this region is below the critical accretion rate.  Thus, our result suggests a moderate WD mass ($\leq 1.1$ M$_\odot$) in CM Mic. Under an assumption of $M_{\rm WD}=0.8$ M$_\odot$ as the typical WD mass in CVs, the standard disc model implies the accretion and mass-transfer rates of CM Mic in the standstill as $\simeq1.2 \times 10^{-9}$ M$\odot$ yr$^{-1}$, as plotted in Fig. \ref{fig:SED}. This value is more than an order of magnitude larger than the mass-transfer rate in the standard evolution model of CVs \citep[$\simeq 7\times10^{-11}$ M$_\odot$ yr$^{-1}$ at the orbital period of 0.0765 d; ][]{kni11CVdonor}.

\subsection{Doppler tomography and the origin of emission lines}
\label{sec:5.2}

\begin{figure}
    \begin{center}
    \includegraphics[width=\linewidth]{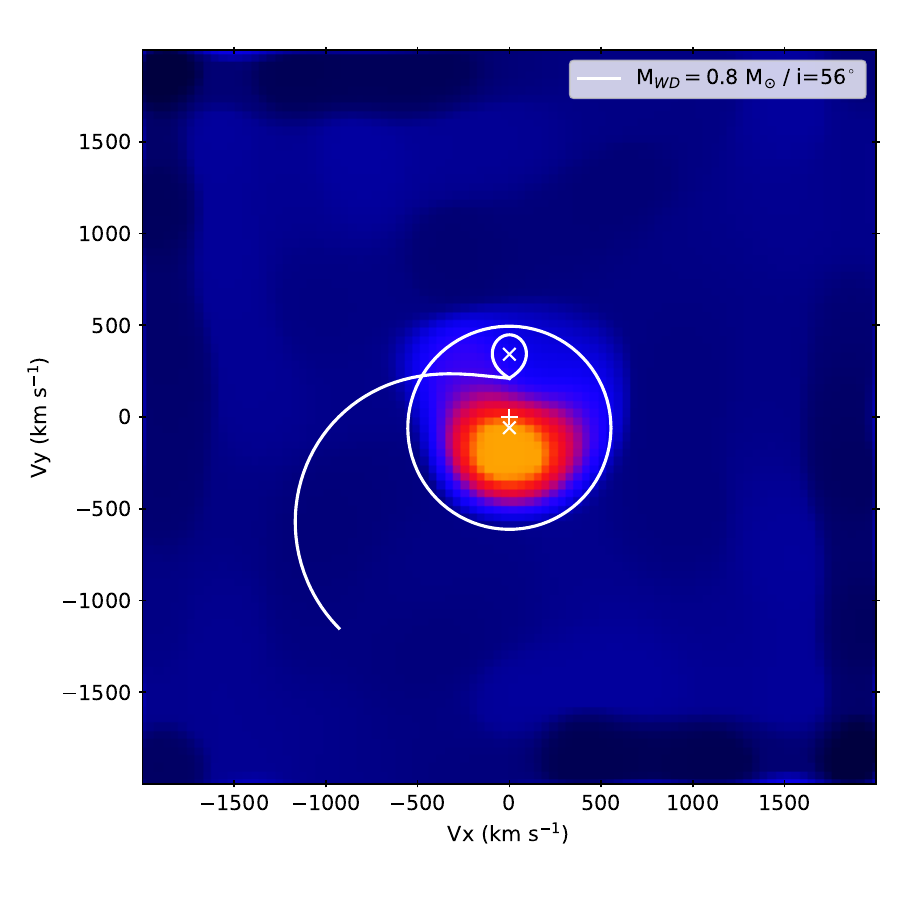}
    \end{center}
    \caption{
    Doppler map of H$\alpha$. 
    The velocities of the centre of the binary mass, WD, Roche potential of the secondary star, and ballistic stream are calculated assuming $P_{\rm orb} = 0.077059$ d and $q=0.17$, in addition to $K_1=59$ km s$^{-1}$ for the solid lines. The circle indicates the Kepler velocity at the 3:1 tidal resonance radius for these binary parameters.
    \label{fig:DopMap}
    }
\end{figure}

Doppler tomography, first introduced by \citet{DopplerTomography}, reconstructs the line emissivity on the orbital plane in the velocity frame from time-resolved spectra of emission lines. This method has been used to isolate and study the origin of the line-emitting components in CVs and compact binary systems. We used the Doppler tomography code developed by \citet{uem15DTTVM}, which employs Total Variation Minimization. The ephemeris of the input spectra was determined following Eq. \ref{eq:ephem}, and the $\gamma$ velocity of H$\alpha$ was subtracted before the mapping.

The generated Doppler map of H$\alpha$ is presented in Fig. \ref{fig:DopMap}. The Roche lobe geometry is plotted for the obtained $K_1=59$ km s$^{-1}$ and $q=0.17$. We also plot the Kepler velocity at the 3:1 tidal resonance radius ($\sim553$ km s$^{-1}$).  The Doppler map is dominated by a single bright region at ($V_{\rm x}$, $V_{\rm y}$) $\simeq$ (0, $-200$) km s$^{-1}$, rather than a ring-like structure expected from an accretion disc. Such a localized structure on Doppler maps in compact binaries has been linked to various binary components.  A hot spot is the most common origin in non-magnetic CVs \citep[e.g.,][]{DopplerTomography}. However, this scenario is not supported by its location away from where a hotspot is expected, and its slower velocity than the outermost disc.
An irradiated secondary star is sometimes present in Doppler maps and trailed spectra as a narrow emission component, especially in high-state CVs \citep[e.g.,][]{mar90ippeg, ste01wzsgesecondary}. In this case, the orbital phase of the irradiated secondary must shift by 0.5 orbital phase from those of the WD and accretion disc. This is not the case in CM Mic.

So-called SW Sex-type NLs are characterized by narrow and strong emission lines modulating at the orbital period, which appear as a relatively compact region in the Doppler map \citep[e.g., ][]{tho91pxand, rod07swsex, sch15swsex}, with a velocity slower than expected in a Keplerian disc. 
One suggested origin of these emission lines in SW Sex-type NLs is associated with an accretion column onto a weakly-magnetized WD \citep[e.g.,][]{cas96v795her, hoa03dwuma}. This is less likely in CM Mic because we do not identify any suspicious WD spin period in the periodogram. It is still worth noting that a periodicity in circular polarization, which would be linked to the spin period of a magnetic WD, is not necessarily detected in broad-band photometry \citep{lim21SWSexasIP}.  
Compared to these possibilities, disc winds provide a more favourable scenario. Disc winds are observed both in NL and standstills of Z Cam-type DNe, in the form of UV and optical P Cygni profiles \citep[e.g., ][]{lad89CVIUE, nog99atcnc, fro05cvoutflow, cun23nloutflow}. In the context of high-state CVs, optical emission lines narrower than expected from a Keplerian disc are also regarded as the smoking-gun feature of disc winds \citep[e.g., ][]{mur96diskwind, mat15CVdiskwind, tam24dnwind}. An occasional P Cygni profile in He~\textsc{i}~5876 supports the interpretation that the primary source of the narrow emission components in CM Mic is disc winds. The most plausible explanation of the transient nature of the P-Cygni profile is clumpy winds, implicated in both observations and simulations \citep{cun23nloutflow, mos26clumpywind}; meanwhile, the wind always presents and forms narrow emission components.

\subsection{CM Mic among ER UMa-type DNe and high mass-transfer rate CVs below the period gap}
\label{sec:5.3}

Table \ref{tab:3} summarizes CM Mic and selected non-magnetic CVs with high mass-transfer rates below the period gap. V1974 Cyg and CP Pup are post-nova NLs below the period gap. The short-lived bursts have been observed in CP Pup, which is now associated with micronovae \citep[][]{ver24cppup}. All other systems have shown the ER UMa-type DN states with supercycles $C_{\rm SO}$ less than 100 d. Long superoutbursts are observed in CM Mic, RZ LMi, and BK Lyn.  These systems are plotted on the CV evolutionary diagram (Fig. \ref{fig:binary}). 
The orbital period and mass ratio of CM Mic are close to those of BK Lyn and V1974 Cyg, and much longer and larger than those of classical ER UMa-type DNe found near the period minimum. 
Since there are more ER UMa-type samples with standstills in \citet{kat21erumastandstill, kat23cmmic}, further constraints on their binary parameters, at least superhump periods, may further constrain the distribution of orbital periods of high mass-transfer rate CVs below the period gap.
Because the long superoutbursts are observed both in longer- (CM Mic and BK Lyn) and shorter- (RZ LMi) orbital-period systems, the physical origin of this behaviour would be regulated not strongly by the evolutionary state of the binary but presumably by the mass-transfer rate.

CVs near CM Mic in Fig. \ref{fig:binary} are also remarkable.  PU UMa \citep[$P_{\rm orb}=0.0778805321(5)$ d and  $q=0.182^{+0.009}_{-0.004}$; ][]{mca19DNeclipse} and V342 Cam \citep[$P_{\rm orb}=0.07531(8)$ d, $q=0.164(4)$; ][]{kat13qfromstageA} are rather normal SU UMa-type DNe at this orbital period range, with their supercycles of $\simeq500$ d \citep{vog21socycle}. ASASSN-16eg \citep[$P_{\rm orb}=0.075478(8)$ d and $q=0.166(2)$; ][]{wak17asassn16eg} and RZ Leo \citep[$P_{\rm orb}=0.07626(7)$ d and $q=0.165(6)$; ][]{ish01rzleo, wak17asassn16eg}, on the other hand, are considered as the lowest mass-transfer rate systems at this orbital period range, based on their more energetic superoutbursts, lack of normal outbursts, and longer supercycles ($\geq$6 years in RZ Leo and no previous outbursts in ASASSN-16eg) than standard SU UMa-type DNe \citep[WZ Sge-type DNe; ][]{kat15wzsge, tam26wzsge}. RZ Leo is suspected to harbour a magnetic WD \citep{szk17ccsclrzleo}, which may work to regulate the outburst cycle \citep{mey98wzsge, ham17IPoutburst}.

As discussed in Section \ref{sec:4.1}, the evolutionary status of CM Mic is well located on the standard evolutionary path of CVs on the orbital period-mass ratio diagram. At a glance, the scatter of the non-magnetic CVs with high mass-transfer rates on this diagram is somewhat within the range of that of other standard CVs. 
These points generally support a hibernation scenario explaining the large diversity in mass-transfer rates below the period gap.  Notably, \citet{hil20hibernation} showed that, during the hibernation cycle of nova eruptions, the high mass-transfer rate states can be accomplished not only right after the nova eruption but also that the mass-transfer rate increases by some orders of magnitude towards the next nova eruption on a timescale of a few million years. This could explain the co-existence of high-mass-transfer-rate CVs with and without an apparent association with historical novae. 

It, however, must be noted that the standard evolutionary path and those of CVs harbouring an evolved secondary star with the He core intersect below the period gap around $P_{\rm orb}\sim$0.07 d in the orbital period--secondary star mass diagram \citep[e.g., ][]{kal16evolcv, bel23amcvnevol}. They showed that these systems with evolved secondary stars can indeed have a mass-transfer rate of an order of $10^{-9}$ M$_\odot$ yr$^{-1}$ even below the period gap. Hence, a direct measurement of the properties of the secondary star in CVs with high mass-transfer rates is still required to distinguish these scenarios. 

In either case, it is clear that a monotonically decreasing mass-transfer rate from the last nova eruption, originally suggested for BK Lyn to explain its behaviour before 2012 by \citet{pat13bklyn}, is no longer the case for BK Lyn or CM Mic given their states switching between the standstill and DN outbursts over the years. There is also increasing evidence for the secure change of supercycles in standard ER UMa-type DNe, which might be associated with stellar activity cycles similar to the 11-year cycle in the Sun \citep[][and references therein]{med26eruma}. Overall, such a diversity of non-magnetic CVs from the most (CM Mic) to the least active (e.g, ASASSN-16eg, RZ Leo) within a small range of orbital periods ($P_{\rm orb} \sim$ 0.074--0.078 d) and mass ratios ($q \sim$ 0.16--0.18) highlights a huge challenge continuing in understanding the origins of angular momentum loss and high mass-transfer rate in CVs below the period gap.

\subsection{CM Mic as the benchmark system of eccentric discs in high mass-transfer rate systems}
\label{sec:5.4}

It has been established that both positive and negative superhumps, their periods, and their period derivatives provide extensive insights into the states and time evolutions of accretion discs in superoutbursts and standstills, and the relations between systems \citep[e.g., ][]{pat99SH, osa13v1504cygKepler, kat16rzlmi}.  
Our analyses revealed that CM Mic shows both the DN and standstill states, extensively covered by TESS for timing analysis, and supported by the binary parameters based on our time-resolved spectroscopic observations. These points make CM Mic an ideal laboratory for directly comparing the superhump properties during the superoutburst and standstill within a single system.


\subsubsection{Change in the mass-transfer rate in CM Mic}

In addition to a succession of reproducing the superoutburst behaviours of ER UMa-type DNe, \citet{osa95eruma, osa95rzlmi} showed that as a mass-transfer rate $\dot{M}_{\rm tr}$ approaches to the critical accretion rate $\dot{M}_{\rm crit}$, the superoutburst duration $t_{\rm supermax}$ lengthens rapidly (Equation \ref{eq:smax}),  

\begin{equation}
    t_{\rm supermax} \sim t_{\rm vis} \left[ f_M / \left( 1-1/e \right)\right] \left[1 - \left( \dot{M}_{\rm tr}/\dot{M}_{\rm crit} \right)\right]^{-1/2}
    \label{eq:smax}
\end{equation}

\noindent
where $t_{\rm vis}$ is the viscous depletion timescale \citep[Equation (49) in][]{osa89suuma}.
$f_M$ represents the fraction of the disc mass accreted during a superoutburst in Equation \ref{eq:discfrac}, where $R_{\rm d,~crit}$ and $R_0$ are the disc radii at the start and end of a superoutburst. Here $R_{\rm d,~crit}$ is assumed to be equal to the 3:1 tidal resonance radius \citep{whi88tidal}. 

\begin{equation}
    f_M = 1 - \left(R_0 / R_{\rm d,crit} \right)^{3.0}
    \label{eq:discfrac}
\end{equation}

\noindent
With this model and $R_0=0.42A$, \citet{kat16rzlmi} showed that the superoutbursts in RZ LMi ranging from 6 to 48 d can be explained by the change in the mass-transfer rate from $\dot{M}_{\rm tr}/\dot{M}_{\rm crit}$=0.5 to 0.99. We here substitute the binary parameters with those of CM Mic and assume $M_{\rm WD}=0.8$ M$_\odot$. Then the superoutburst duration in CM Mic ranging 18--48 d corresponds to $\dot{M}_{\rm tr}/\dot{M}_{\rm crit}$ varying 0.95--0.99 or 0.7--0.96 assuming $R_0=0.42A$ (the RZ LMi model) or $R_0=0.35A$ (the ER UMa model), respectively \citep{osa95rzlmi}. Thus, the amplitude of change in the mass-transfer rate in CM Mic is a factor of $\geq$1.05--1.4, which largely agrees with that observed in RZ LMi (a factor of $\simeq2$). In Z Cam-type DNe, a similar (factor of $\sim2$) amplitude of variation in mass-transfer rates has been found \citep{bua01zcam, dub18diskinstability}. On the other hand, in polars and VY Scl-type NLs of CVs, a large change by orders of magnitude or even a complete cessation of mass transfer has been discussed \citep[e.g., ][]{kin98DI, hes00amherMdotvariation}. This point supports that the observed behaviours in CM Mic, RZ LMi, and BK Lyn are really an analogue of Z Cam-type DNe below the period gap, and their underlying mechanism of fluctuating mass-transfer rates might be the same.

Compared to the duration of superoutbursts varying by a factor of about two, the waiting time from the rapid decline of the superoutburst to the next superoutburst ($\simeq$30--35 d) does not change in the same manner.  This can be understood as its different dependence on the mass-transfer rate from that of the duration of superoutbursts (Eq. \ref{eq:smax}). \citet{osa95eruma} showed that the waiting time of the next superoutburst $t_{\rm wait-S}$, i.e., time from the end of a superoutburst or standstill to the start of the next superoutburst, is described as $t_{\rm wait-S} \propto \dot{M}_{\rm tr}^{-1}$. It is clear from this and Equation \ref{eq:smax} that, in the case where $\dot{M}_{\rm tr}$ is close to the critical accretion rate $\dot{M}_{\rm crit}$, superoutburst durations are much more sensitive to the mass-transfer rate.


\subsubsection{Positive superhump period in the standstill}

During the 2025--2026 standstill of CM Mic, we find a positive superhump period ($\simeq$0.08034 d), establishing its nature as a permanent superhumper. A natural question is which superhump stage this period corresponds to, which can imply the structure of the accretion disc in standstill. The superhump period excess $\epsilon$ (=$P_{\rm SH}/P_{\rm orb}-1$) of permanent superhumps is 4.2(1)\% in CM Mic. BK Lyn showed a similar superhump period excess \citep[$\epsilon\simeq4.6\%$: ][]{pat13bklyn} in standstill. This is larger than the expected superhump period excesses in the stage C superhumps at the orbital period of CM Mic \citep[$\epsilon\simeq 3.0\%$;][]{Pdot2}, although stage C superhumps are not yet identified in CM Mic. Indeed, this observed superhump period is consistent with the stage B superhumps around $E\simeq180$ in the superoutburst of Sector 29. Thus, based on superhump periods, the accretion disc of CM Mic in standstill and presumably discs of other permanent superhumpers can be identical to those in the middle of stage B superhumps in SU UMa-type DNe. This is indeed supported by the fact that DNe and permanent superhumpers follow more or less the same relation between the mass ratio and the global superhump period excess, which most likely reflects the stage B superhumps, with limited coverage from the ground-based observations \citep[e.g.,][]{pat05SH}.

This implication is readily expected in the thermal-tidal instability model \citep{osa13v344lyrv1504cyg, kat13qfromstageA}. In this model, the eccentricity first grows at the 3:1 tidal resonance radius, corresponding to the stage A superhumps. Stage B superhumps grow once the eccentricity propagates through the entire disc, and the decreasing pressure effect due to the lowering accretion rate is observed as the monotonous increase of the stage B superhump period.  During standstills, the disc is expected to be thermally stable, the same as that in the superoutburst. The presence of positive superhumps throughout Sector 94 implies that the disc extends to the 3:1 tidal resonance radius and tidal instability is maintained in the standstill. The month-to-year timescales of standstill, compared to the day timescales of stage A superhumps, must be long enough for the eccentricity to propagate through the thermally stable disc. In such a condition, the superhump period is determined by a combination of the dynamical precession rate and the pressure effect \citep{lub92SH}. This is the same view of discs in stage B superhumps. Moreover, the stable superhump period during the standstill of our observations implies that the pressure effect, and hence the accretion rate, does not change significantly over the observed period. In other words, if one can constrain the superhump period derivative during the standstill,  it may be considered as the timescale of variation in the mass-transfer rate.

As mentioned above, the standstill superhump period is consistent with the stage B superhumps in the middle of the superoutburst, when the system is still on the superoutburst decline and $\simeq0.1$ mag brighter than in the standstills. The pressure effect in the form of the precession rate is expressed as $\omega_{\rm press} \propto (c / \tan i)^{2}$, where $c$ and $i$ are the gas sound speed and characteristic pitch angle of the eccentric mode \citep{lub92SH, mon01SH, pea06SH}. The sound speed has a positive dependence on the accretion rate. The superhump period in the standstill being the same as that in the brighter superoutburst decline implies that the pitch angle of the eccentric mode is narrower in the standstill. This might be because either the long standstill duration or the tidal dissipation at the hotspot levels out the eccentricity. The smaller superhump amplitude in the standstill supports this interpretation.

\subsubsection{Origin of long superoutbursts and standstills in CM Mic}

One natural question on CM Mic is whether its standstill is an extension of the plateau phase of the long superoutbursts. As mentioned in Sec \ref{sec:1}, similar long superoutbursts are also observed in BK Lyn and RZ LMi. The optical brightness in the plateau phase in both CM Mic and BK Lyn is well similar to that in the standstills. In CM Mic, at least one standstill (the 2025--2026 standstill) likely started as an extension of a superoutburst, supporting the idea that standstills and long superoutbursts are identical events, but somehow it is terminated earlier in the long superoutbursts.  On the other hand, the stage B superhump period during the superoutburst of CM Mic in Sector 27 was further prolonged to $\simeq$0.0806 d beyond the superhump period in the standstill. 

Assuming that $\simeq$0.0806 d is the longest superhump period in stage B superhumps in a superoutburst, then it monotonically decreased to $\simeq$0.0803 d in Sector 94, which started $\simeq50$ d (or $\simeq620$ cycles) after the first superoutburst in 2025, the expected $P_{\rm dot}$ is $\simeq6\times10^{-6}$. This is larger than the upper limit of $|P_{\rm dot}|\leq2.3(1.1)\times10^{-6}$ in Sector 94. This implies either that the superhump period rapidly evolves at some point during the transition from the superoutburst to the standstill, or that the superhump period stabilizes in the middle of the stage B superhumps before entering the standstill. The latter is more favoured by the fact that the $O-C$ diagrams of superhumps during the long superoutburst in RZ LMi do not show any phase jump or negative period derivatives \citep{kat16rzlmi}. Future long-baseline observations covering the entire long superoutburst from the outburst maximum to the rapid decline may distinguish these scenarios.

Compared to the standstill in CM Mic with positive superhumps, the standstill in NY Ser before the superoutburst showed no positive superhumps \citep{kat19nyser}. It has also been found that some permanent superhumpers above the period gaps do not necessarily show positive superhumps in all TESS Sectors \citep{bru23tesscvsII}. Hence, a decoupling between thermal and tidal instability is really the case in some high-state CVs, as suggested by \citet{osa95rzlmi, hel01eruma} for ER UMa-type DNe. CM Mic shows a slight dimming of $\simeq0.3$ mag for $\simeq10$ d before the first superoutburst in 2025. This can be an analogue of such a thermally stable disc without superhumps. If this dimming event is caused by a propagating cooling wave throughout the entire disc, the observed timescale is too long compared to the rapid decline in other outbursts, only 1--2 d in CM Mic. A transition of the cooling wave only in the outermost part of the disc might explain this if the (part of) mass transfer is directly fed into the inner disc due to the tilted disc or the mass overflow \citep[e.g.,][]{kim19iwandmodel}. Another possible explanation is that the disc remains thermally stable due to a high mass-transfer rate, but somehow the eccentricity in the disc quenches and the disc returns to a circular shape.  In this case, angular momentum accumulates in the thermally-stable disc, and eventually a superoutburst is triggered, as speculated in NY Ser. These scenarios can be distinguished by future time-resolved observations and (non-)detection of positive superhumps in this phase.



\section{Summary}
\label{sec:6}

We analyse the intensive optical observations of CM Mic, a DN system with highly frequent superoutbursts and standstills. We aim to investigate its binary parameters, the origin of its high mass-transfer rate below the period gap, and the accretion disc structure in permanent superhumpers. 
Our primary results can be summarized as follows:

\begin{itemize}
\item %
CM Mic has shown both the DN superoutburst and standstill states over the years. The duration of the standstills ranges from 280 to 850 d. At least the 2025--2026 standstill directly follows a superoutburst. Its supercycle also varies from 37 to 86 d. The longer supercycle is associated with the long superoutburst accompanied by a bright and stable phase around 15.7 mag lasting 7--30 d before the rapid decline. Based on the thermal-tidal instability model, the alternation between the DN and standstill states requires a change in the mass-transfer rate by a factor of $\geq$1.05--1.4 near the critical value. 

\item %
Based on the ground-based and TESS observations, we find that CM Mic in the standstill shows positive superhumps with a period of 0.080340(3) d and a single-peaked profile, consistent with those during superoutbursts. Thus, the accretion disc of CM Mic maintains the tidal instability and behaves as a permanent superhumper. The upper limit of its period derivative ($|P_{\rm dot}|$ $\leq$ 2.3(1.1) $\times 10^{-6}$) is smaller than that during stage B superhumps of superoutbursts in CM Mic and other ER UMa-type DNe.

\item %
From the radial velocities of the Balmer lines, we find its spectroscopic period to be 0.077059(3) d. By interpreting this as the orbital period, the superhump period excess in stage A superhumps yields its mass ratio as 0.17(1). These values suggest that CM Mic is located along the standard evolutionary path of CVs on the orbital period--mass ratio diagram. 
CVs with similar binary parameters ($P_{\rm orb}$ of 0.074--0.078 d and $q$ of 0.16--0.18) include both the most active CVs below the gap (e.g., CM Mic) and the least active ones (e.g., RZ Leo, ASASSN-16eg).  
One possible explanation for CM Mic and this diversity is an evolved secondary, which still requires future observations of the secondary star itself for confirmation. Another possibility is a hibernation cycle of nova eruptions, although CM Mic has not been associated with any historical novae. A monotonically decreasing mass-transfer rate after the nova eruption is unlikely given the alternation between the standstill and DN states over the years in CM Mic and BK Lyn.

\item %
The Balmer emission components are too slow to be explained with those originating from an accretion disc or a hot spot located at the outermost disc, under appropriate binary parameters. Together with a transient P-Cygni profile observed in He~\textsc{i}~5876, the primary origin of the narrow emission components is most likely disc winds, with the broader absorption components originating from the optically-thick accretion disc.

\item %
We find that the standstill superhump period agrees with that of stage B superhumps during a superoutburst. This is readily expected in the thermal-tidal instability model, given the continuous excitation of tidal instability during the standstill for months to years. 
More precisely, the observed superhump period in the standstill is shorter than the longest period during the stage B superhumps at the later phase of a superoutburst. This may be accomplished by a narrower pitch angle of the eccentric mode in the disc in the standstill. The undetected $P_{\rm dot}$ during the TESS Sector 94 implies that the timescale of changes in the accretion, hence mass-transfer rates, is longer than the duration of the TESS observations. Future longer-baseline time-resolved observations may prove these points.

\end{itemize}


\section*{Acknowledgements}

The ground-based observations reported in this paper were obtained with the Southern African Large Telescope (SALT), the 1.9m telescope, and the Lesedi telescope at the Sutherland Observatory of the South African Astronomical Observatory (SAAO). 
This paper includes data collected with the TESS mission, obtained from the MAST data archive at the Space Telescope Science Institute (STScI). Funding for US Institutions for the TESS mission is provided by the NASA Explorer Program. STScI is operated by the Association of Universities for Research in Astronomy, Inc., under NASA contract NAS 5–26555. We acknowledge Simone Scaringi for including CM Mic in their GI targets. 
We also thank Daisaku Nogami for useful discussions.
This work has made use of data from the Asteroid Terrestrial-impact Last Alert System (ATLAS) project. The Asteroid Terrestrial-impact Last Alert System (ATLAS) project is primarily funded to search for near earth asteroids through NASA grants NN12AR55G, 80NSSC18K0284, and 80NSSC18K1575; byproducts of the NEO search include images and catalogs from the survey area. This work was partially funded by Kepler/K2 grant J1944/80NSSC19K0112 and HST GO-15889, and STFC grants ST/T000198/1 and ST/S006109/1. The ATLAS science products have been made possible through the contributions of the University of Hawaii Institute for Astronomy, the Queen’s University Belfast, the Space Telescope Science Institute, the South African Astronomical Observatory, and The Millennium Institute of Astrophysics (MAS), Chile.

\section*{Data Availability}

TESS light curves are available at the MAST data archive of the STScI (\url{https://archive.stsci.edu/}). The SALT data will become public on the SALT archive after the proprietary period (\url{https://ssda.saao.ac.za/}). Other data from the 1.9m and Lesedi telescopes are available upon request to the corresponding author. The ASAS-SN, ATLAS, ZTF, and Gaia light curves can be downloaded from their webpages.



\bibliographystyle{mnras}
\bibliography{cvs} 



\clearpage
\appendix

\renewcommand{\thetable}{A\arabic{table}}
\renewcommand{\thefigure}{A\arabic{figure}}
\newcolumntype{V}{!{\color{black}\vrule width 0.6pt}}

\section{Recent light curve of BK Lyn}
\label{sec:bklyn}

The long-term light curves of BK Lyn were downloaded from ASASSN and ATLAS in the same manner as CM Mic. In addition, we obtained the ZTF light curve from its DR24 \citep{ztf_cite, ZTF}. BK Lyn entered the standstill state in late 2013 \citep{Pdot4}. This standstill continued until early 2025, and then BK Lyn showed three consecutive superoutbursts. The first and third superoutbursts seem to be long superoutbursts lasting for $\simeq$50 d, while the duration of the second one was $\simeq$17 d. The supercycles were 76 and 40 d. The ATLAS data shows that BK Lyn has already returned to the standstill state in early 2026. Thus, this DN state lasted for less than a year, compared to the previous outburst state, which lasted from 2005 to 2013. 

\begin{figure}
    \begin{center}
    \includegraphics[width=\linewidth]{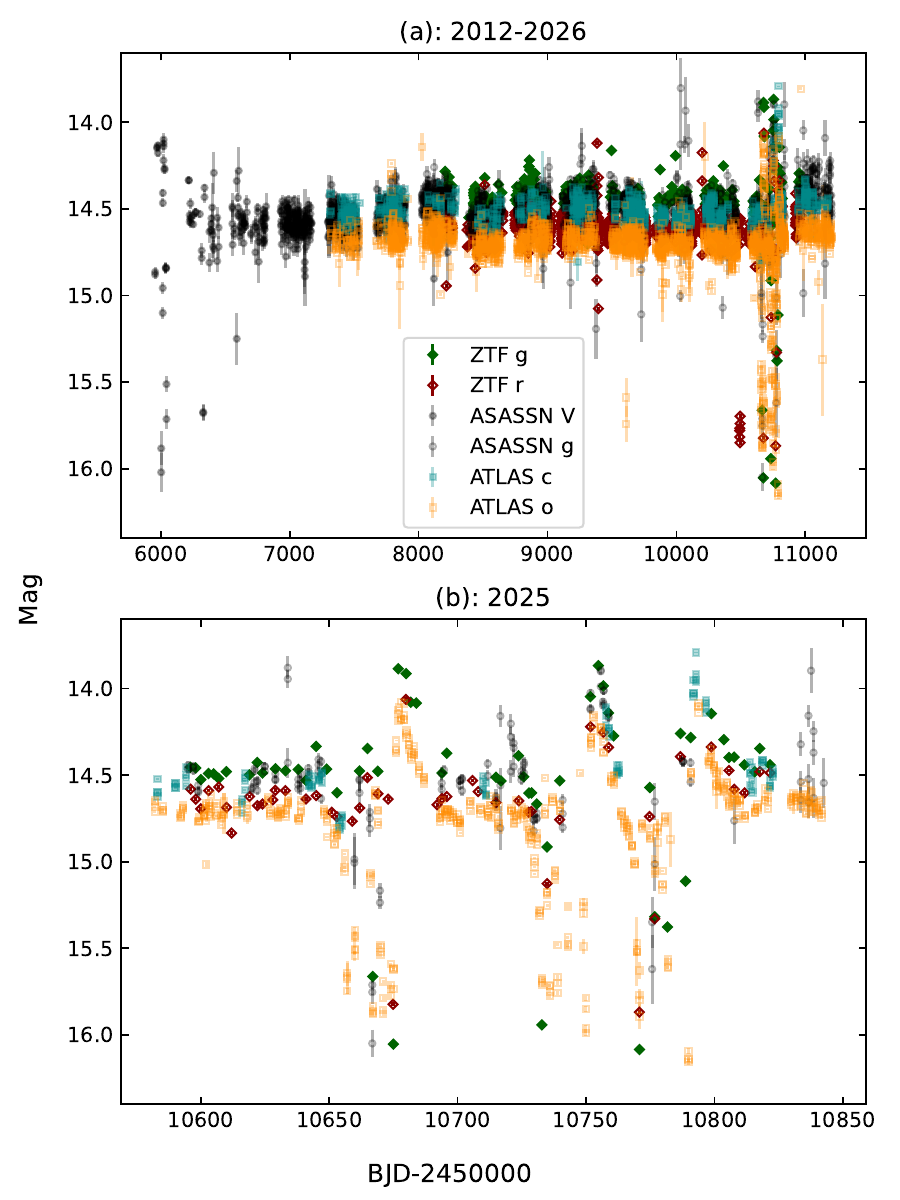}
    \end{center}
    \caption{
    Panel (a): the long-term light curve of BK Lyn from ASASSN, ATLAS, and ZTF. 
    Panel (b): the zoomed light curve in 2025, showing three consecutive superoutbursts.
    \label{fig:bklyn}
    }
\end{figure}

\section{Observation logs}

\begin{table*}
	\centering
    \caption{The log of ground-based time-resolved observations}\label{tab:log}
	\begin{tabular}{cccccc} 
  \hline      
    Mid BJD & Telescope $+$ Camera & Mode & Band / Grating & Exposure time [s] & Number of images \\
    \hline
    2460894.47 & Lesedi $+$ Mookodi & Photometry & $g$ & 15 & 449 \\
    2460914.47 & Lesedi $+$ Mookodi & Photometry & $g$ & 15 & 959 \\
    2460915.42 & Lesedi $+$ Mookodi & Photometry & $g$ & 15 & 959 \\
    2460920.35 & Lesedi $+$ Mookodi & Photometry & $g$ & 15 & 717 \\
    2460921.30 & Lesedi $+$ Mookodi & Photometry & $g$ & 15 & 220 \\
    \hline
    2460856.42 & SALT $+$ RSS & Spectroscopy & PG0900 & 300 & 8 \\
    2460871.37 & SALT $+$ RSS & Spectroscopy & PG0900 & 300 & 8 \\
    2460884.58 & SALT $+$ RSS & Spectroscopy & PG0900 & 300 & 8 \\
    2460914.50 & SALT $+$ RSS & Spectroscopy & PG0900 & 300 & 8 \\
    2460915.50 & SALT $+$ RSS & Spectroscopy & PG0900 & 300 & 8 \\
    2460918.49 & SALT $+$ RSS & Spectroscopy & PG0900 & 300 & 8 \\
    2460919.24 & SALT $+$ RSS & Spectroscopy & PG0900 & 300 & 8 \\
    2460919.49 & SALT $+$ RSS & Spectroscopy & PG0900 & 300 & 8 \\
    2460920.48 & SALT $+$ RSS & Spectroscopy & PG0900 & 300 & 8 \\
    2460944.42 & SALT $+$ RSS & Spectroscopy & PG0900 & 300 & 8 \\
    2460968.35 & SALT $+$ RSS & Spectroscopy & PG0900 & 300 & 8 \\
    2460972.34 & SALT $+$ RSS & Spectroscopy & PG0900 & 300 & 8 \\
    2460973.34 & SALT $+$ RSS & Spectroscopy & PG0900 & 300 & 8 \\
    \hline
    2460915.42 & 1.9m $+$ SpUpNIC & Spectroscopy & Grating 6 & 600 & 37 \\    
    2460918.47 & 1.9m $+$ SpUpNIC & Spectroscopy & Grating 6 & 600 & 16 \\
    2460917.39 & 1.9m $+$ SpUpNIC & Spectroscopy & Grating 6 & 600 & 39 \\
    \hline
	\end{tabular}
\end{table*}

\begin{table*}
	\centering
    \caption{The equivalent width (EW) and full-width at half maximum (FWHM) of the Balmer series observed by SALT/RSS.}
    \label{tab:lines}
	\begin{tabular}{ccccccccc} 
  \hline      
     & \multicolumn{3}{c}{H$\gamma$} & \multicolumn{3}{c}{H$\beta$} & \multicolumn{2}{c}{H$\alpha$}\\
    &  & Emission & Absorption &  & Emission & Absorption &  &  \\
   Mid BJD & EW & FWHM & FWHM & EW & FWHM & FWHM & EW & FWHM \\
     & [\AA] & [\AA] & [\AA] & [\AA] & [\AA] & [\AA] & [\AA] & [\AA] \\
    \hline
2460856.42 & 2.0(6) & 13(1) & 33(3) & $-$0.4(8) & 15(1) & 32(3) & $-$8.7(1.0) & 16.1(1) \\
2460871.37 & 2.2(7) & 12(2) & 33(4) & 0.5(9) & 15(1) & 31(3) & $-$7.8(1.1) & 16.1(2) \\
2460884.58 & 2.6(6) & 17(3) & 27(4) & 1.7(8) & 17(2) & 31(3) & $-$6.4(9) & 16.7(2) \\
2460914.50 & 1.9(9) & 16(3) & 25(5) & 0.2(1.0) & 15(1) & 30(4) & $-$7.6(1.2) & 14.9(2) \\
2460915.50 & 2.1(7) & 13(1) & 35(3) & $-$0.4(9) & 17(1) & 31(4) & $-$8.5(1.0) & 16.9(2) \\
2460918.48 & 2.4(7) & 13(1) & 33(3) & 0.7(8) & 17(1) & 30(4) & $-$7.7(1.0) & 17.1(2) \\
2460919.49 & 2.0(6) & 13(1) & 34(3) & 0.6(8) & 17(2) & 31(4) & $-$7.6(9) & 17.4(2) \\
2460920.48 & 1.9(8) & 18(4) & 25(6) & 0.5(1.0) & 20(6) & 26(8) & $-$7.1(1.3) & 17.7(3) \\
2460944.42 & 1.8(7) & 12(1) & 34(4) & $-$0.9(9) & 14(1) & 32(4) & $-$10.7(1.0) & 16.5(1) \\
2460968.35 & 2.3(7) & 13(1) & 34(3) & 0.8(8) & 14(1) & 34(3) & $-$7.6(1.0) & 16.4(2) \\
2460972.34 & 2.6(7) & 12(1) & 35(3) & 0.4(8) & 14(1) & 32(3) & $-$7.5(1.0) & 15.3(2) \\
2460973.34 & 2.2(7) & 16(3) & 26(4) & 0.5(8) & 17(1) & 29(3) & $-$7.9(1.0) & 16.8(2) \\
    \hline
	\end{tabular}
\end{table*}


\bsp	
\label{lastpage}
\end{document}